\documentclass[12pt]{article}

\usepackage{amssymb}
\usepackage{amsmath}
\usepackage{amsfonts}
\usepackage{geometry}
\usepackage{color}
\usepackage{comment}
\usepackage{footmisc}
\usepackage{subcaption}
\usepackage{hyperref}
\usepackage[inline]{enumitem}
\usepackage[toc,page]{appendix} 
\usepackage{tocloft} 
\usepackage{graphicx}
\usepackage{mathptmx}
\usepackage[singlespacing]{setspace}
\usepackage{fancyhdr}
\usepackage{natbib}
\usepackage{ulem}
\usepackage{xcolor}
\usepackage{array}
\usepackage[most]{tcolorbox}
\usepackage{booktabs}
\usepackage{tabularx}
\usepackage{multirow}
\usepackage{makecell}
\usepackage{mathtools}
\usepackage{colortbl} 

\usepackage[linesnumbered,ruled,vlined]{algorithm2e}
\setcitestyle{authoryear,open={(},close={)}}
\graphicspath{{images/}{images/si/}}

\newtheorem{hyp}{Hypothesis}
\newtheorem{subhyp}{Hypothesis}[hyp]

\makeatletter\renewcommand{\@begintheorem}[2]{\trivlist\item[\hskip\labelsep{\bfseries H#2:}]\itshape}\makeatother 

\newcolumntype{L}[1]{>{\raggedright\let\newline\\arraybackslash\hspace{0pt}}m{#1}}
\newcolumntype{C}[1]{>{\centering\let\newline\\arraybackslash\hspace{0pt}}m{#1}}
\newcolumntype{R}[1]{>{\raggedleft\let\newline\\arraybackslash\hspace{0pt}}m{#1}}

\newcommand{\note}[1]{\par\vspace{5pt}%
  \noindent\begin{minipage}{\linewidth}\singlespacing\small #1\end{minipage}\par}
\newcommand{\figcap}[1]{\par\vspace{2pt}{\singlespacing\small #1\par}}


\newcommand{\appsection}[1]{\clearpage\section*{#1}}
\newcommand{\appsub}[1]{\subsection*{#1}}

\newtcolorbox{outlinebox}{
  colback=gray!10, colframe=black,
  title=OUTLINE,
  boxrule=0.8pt,
  arc=4pt,
  left=6pt, right=6pt, top=6pt, bottom=6pt,
}

\title{
\vspace{-0.7em}
Preaching to the Choir: Audience Curation and Controversial Sharing on Digital Platforms
}

\author{
Vladimir Martirosyan\thanks{Corresponding authors: \href{mailto:martiros@umd.edu}{martiros@umd.edu}, \href{mailto:eaman@umd.edu}{eaman@umd.edu}} \\ {\normalsize University of Maryland}
\and Irene V. Pasquetto \\ {\normalsize University of Maryland}
\and Matthew Baum \\ {\normalsize Harvard University}
\and Eaman Jahani\footnotemark[1] \\ {\normalsize University of Maryland and MIT IDE}
}

\date{}

\makeatletter 
\renewcommand\subsection{\@startsection{subsection}{2}{\z@}{-3.25ex\@plus -1ex \@minus -.2ex}{1.5ex \@plus .2ex}{\normalfont\large\bfseries\raggedright}}
\makeatother
\begin{document}

\maketitle
\vspace{-3em}
\begin{abstract}
Platforms try to curb controversial content by making it socially costly to share, for example through public notes and visible credibility scores. This approach follows the logic of spiral of silence theory, in which people who fear social disapproval withhold views they expect others to reject. Yet the theory assumes a largely fixed audience, whereas digital platforms let users choose who receives their content. We examine whether the people most sensitive to social disapproval share less controversial content on platforms where they can choose their audience, using survey-experimental data from 2,740 respondents in India, Pakistan, and Nigeria. We show that controversy lowers sharing intentions overall, but respondents higher in fear of isolation and willingness to self-censor generally report greater intentions to share controversial content. They also describe audiences that are more predictable and include a larger proportion of strong ties. To account for this pattern, we extend the spiral of silence theory with ``audience curation,'' the idea that users manage the social risk of sharing by choosing who receives and evaluates their content. Social pressure may thus redirect controversial expression toward supportive audiences as well as suppress it. Platform governance should therefore look beyond content moderation to platform affordances and consider whether interventions that rely on social disapproval remain effective when users can choose who judges them.

\medskip
\noindent \textbf{Keywords:} spiral of silence, platform governance, user behavior, social media, self-censorship
\end{abstract}

\clearpage

\section{Introduction}

Controversial content shared online can be partisan, hostile, misleading, or of doubtful credibility \citep{watts_measuring_2021}. Such content is not harmful by definition, and some of it is accurate and worth hearing. Yet its circulation can have significant social consequences that can extend beyond online environments. For example, in Germany, anti-refugee sentiment on Facebook predicted attacks on refugees in municipalities with heavier social media use, and this association weakened during internet and Facebook outages \citep{muller_fanning_2021}. Also, driven and exacerbated by political hostility, posts about the opposing political side are in some cases shared about twice as often as posts about one's own side \citep{rathje_out-group_2021}. Platforms and their advertisers face consequences as well. Consumers lower their demand for companies whose advertising funds troubling content \citep{ahmad_companies_2024}, and the European Union requires the largest platforms to assess and mitigate the systemic risks their services create \citep{european_parliament_and_council_of_the_european_union_regulation_2022}.

Platforms and civic organizations have responded in part by raising the social cost of sharing such content, so that users think twice before passing it on. X, and more recently Meta and TikTok, attach crowd-written notes to disputed posts in public view \citep{meta_testing_2025,presser_rolling_2025}. Authors on X delete noted posts more often when the note is public, a response attributed to reputational concern \citep{gao_can_2026}. Likewise, public credibility scores displayed on users' own accounts reduce the behavior they target \citep{prike_source-credibility_2024}. On WhatsApp, debunking messages become more effective when they come from known contacts in one's audience \citep{pasquetto_social_2022}.

The common premise among the above efforts is that sharing controversial content exposes the sender to disagreement, criticism, and loss of standing, and the prospect of these reputational costs restrains sharing. The spiral of silence theory gives this premise its theoretical justification. People who expect disapproval for a view tend to withhold it because they fear isolation \citep{noelle-neumann_spiral_1974,noelle-neumann_spiral_1984}. Two dispositions mark those most prone to do so: fear of isolation (FOI), a psychological aversion to social exclusion \citep{neuwirth_spiral_2007}, and willingness to self-censor (WTSC), a behavioral tendency to withhold opinions from audiences expected to disagree \citep{hayes_validating_2005}. By this account, the people who worry most about others' judgments should share the least controversial content and be the easiest to deter.

However, the spiral of silence prediction assumes that senders face a given audience able to impose these costs. Digital platforms relax this assumption. Messaging groups, visibility settings, and selective forwarding let users choose who receives a piece of content, a platform affordance we call ``audience curation.'' Someone reluctant to share controversial content with colleagues may readily send it to sympathetic friends. Research on audience controls shows that choosing who receives content can make people willing to share things they would otherwise withhold \citep{sleeper_post_2013,taber_finsta_2020}. This possibility matters most for the people the theory expects to fall silent. Those high in FOI and WTSC have the most to worry from a disapproving audience and therefore the most to gain from finding favorable recipients. The spiral of silence does not predict which tendency prevails when platforms provide audience selection affordances. We examine audience curation on platforms, asking whether FOI and WTSC are associated with less sharing of controversial content, as spiral of silence predicts, or more.

We use survey-experimental data from 2,740 respondents in India, Pakistan, and Nigeria. Respondents evaluated content with randomized attributes, reported intentions to share it through mobile instant messengers (MIM) and social networking services (SNS), and described their intended audiences. Respondents higher in WTSC and FOI reported greater intentions to share. They also described more predictable audiences containing stronger ties, and their own content assessments aligned more closely with those they attributed to their audiences. Together, these patterns are consistent with an ``audience-curation account.'' Following the logic of observable implications \citep{king_designing_1994}, we identify the patterns we would expect to see if audience curation explains the relationship between social sensitivity and sharing.

Our first contribution is to distinguish the motive to avoid social disapproval from the behavioral response of remaining silent. Audience curation provides a potential boundary condition for the relationship between that motive and expression: socially sensitive users may withhold controversial content from some recipients while sharing it with others. This perspective also complements echo chamber research by examining transmission from the sender's perspective. It directs attention to how anticipated social consequences, alongside preferences for congenial information, may contribute to circulation among like-minded people.

Our second contribution concerns the relationship between audience controls and platform governance. Public corrections and visible credibility signals can discourage problematic sharing by making reputational consequences salient \citep{gao_can_2026,prike_source-credibility_2024}. Our findings suggest that the effectiveness of these approaches may depend on whom users address and the consequences they anticipate from those recipients. For platform managers and policymakers, audience controls warrant attention both as tools for encouraging participation and as affordances that may limit the effectiveness of reputational interventions. Evaluating those interventions requires considering whom users expect to reach and whose judgment matters to them.

\section{Literature and Research Hypotheses}

This section reviews research on controversial claims and the spiral of silence, introduces audience curation as the lens we use to develop our hypotheses, distinguishes it from echo chambers, and states the hypotheses we test.

\subsection{Controversial Content and the Spiral of Silence}

We define controversial content as claims whose implications or credibility can trigger disagreement, making their expression potentially consequential for the speaker's social standing and relationships. Controversy is not an immutable property of a message as it also arises from the relationship among the claim, its sender, and the audience evaluating it \citep{chen_when_2013,pinch_social_1984,venturini_diving_2010}. Political content may be uncontroversial among people who strongly support the same party but socially risky before an ideologically heterogeneous audience. Similarly, an uncertain claim may feel safe to share with recipients expected to believe it but risky when recipients are likely to question the sender's judgment. Research outside information systems (IS) shows that controversy can stimulate discussion while also increasing discomfort and suppressing communication when disagreement threatens social acceptance \citep{chen_when_2013}. Similarly, IS research finds the same restraint when content can be traced to its sender. Group members identified by name contributed fewer and less critical comments than anonymous members \citep{jessup_effects_1990}, and requiring identity verification reduced users' posting of false content \citep{wang_cure_2021}. Our focus is not on the traits of the content itself but on what the sender risks when sharing it. The defining characteristic of controversial content for our purposes is not its falsity, offensiveness, or emotional intensity, but its potential to expose the sender to disagreement, criticism, reputational damage, or relational exclusion. Because that potential depends on the audience, an account of controversial sharing has to say whom the sender expects to reach.

The spiral of silence offers an influential explanation of how these anticipated social consequences restrain expression. The theory proposes that people monitor the prevailing climate of opinion and refrain from voicing views they perceive to be unpopular because they fear social isolation \citep{noelle-neumann_spiral_1974,noelle-neumann_spiral_1984}. Its prediction concerns whether a person speaks or stays silent in a given situation. Two dispositions identify who should be most prone to silence. Fear of isolation (FOI) is a general psychological disposition that captures aversion to social exclusion and the motive the theory places at its core \citep{neuwirth_spiral_2007}. Willingness to self-censor (WTSC) is a general behavioral tendency to withhold opinions from audiences expected to disagree \citep{hayes_validating_2005} and individual differences in it condition how strongly the climate of opinion shapes what people say \citep{hayes_validating_2005}. The theory predicts that people high in FOI and WTSC are more likely to become silent when they anticipate disagreement.

Research on social media has carried the theory online. Audience size, composition, publicness, and anticipated disagreement constrain what people post \citep{barasch_broadcasting_2014,chen_spiral_2018,weeks_too_2023}. The dispositions work as the theory expects. In face-to-face conversation and on Facebook alike, people higher in fear of isolation were less willing to voice support for a party or candidate, an effect that ran through their willingness to self-censor \citep{chan_reluctance_2018}.

A second line of research shows that users often attempt to find ways around these constraints instead of falling silent. Facebook users reported that they would have shared about half of the posts they had withheld if they could have chosen exactly who would see them \citep{sleeper_post_2013}. Others have shown how small, trusted Instagram audiences can enable expressions withheld from larger ones \citep{taber_finsta_2020}.

Taken together, this research shows that the anticipated social consequences of sharing controversial content restrain expression, most of all among people sensitive to disapproval. Like spiral of silence theory, however, most of it treats the audience as given: a person faces a network of a certain size, publicness, and level of disagreement and decides whether to speak before it. That assumption shapes the calculation behind sharing controversial content. A smaller body of work suggests that platform affordances, for example the affordance to choose one's audience, can lower these costs. It lets users direct what they would otherwise withhold to smaller, trusted audiences \citep{sleeper_post_2013,valeriani_political_2018}. Two questions remain open. First, it is not clear what happens to the sharing of controversial content when platforms offer this affordance: whether such content is shared less, as the spiral of silence predicts, or as much or more. Second, it is not clear how FOI and WTSC interact with it. The theory treats these dispositions as sources of silence, but the people highest in them also have the most reason to use the affordance to seek receptive audiences. We take up both questions through the concept of audience curation.

\subsection{Audience Curation}

People have long managed the risks of sharing controversial opinions by choosing confidants and sympathetic settings. Digital platforms make such choices more granular and readily available through messaging groups, close-friends lists, visibility settings, and selective forwarding. These affordances extend the decision from whether to speak before a particular audience to which audience to address. The motivation to avoid isolation need not produce the behavioral response of remaining silent, since individuals concerned about social disapproval may withhold content from audiences expected to disagree while sharing them with receptive recipients.

We conceptualize ``audience curation'', a platform affordance, as the possibility of choosing who receives a particular piece of content \citep{treem_social_2013}. It concerns the sender's control over communication visibility, complementing IS research on what others can learn from visible communication \citep{leonardi_social_2014}. Affordances related to audience curation vary within and across platforms. Mobile instant messaging platforms such as WhatsApp allow users to direct messages to particular individuals or selected chat groups. Facebook supports selective sharing through customized post audiences and private groups. Instagram offers Close Friends lists for sharing content with selected accounts, while X allows users to restrict their posts to approved followers. LinkedIn enables connections-only posts and conversations within private groups. Audience selection can also occur through the choice of a communication space. Reddit users can post within private subreddits whose membership is approved by moderators, while Discord supports private channels accessible only to specified members or roles. These arrangements provide different forms of audience curation. Users may choose individual recipients, define an audience through visibility settings, or address a community whose membership is managed by others. In each case, the sender can decide before sharing who will be in a position to react.

Audience curation changes the calculation on which the spiral of silence rests. Privacy research finds that greater control over the release of information can lead people to disclose more sensitive information \citep{brandimarte_misplaced_2013}. IS research shows the same pattern in the field. After Facebook introduced per-post audience controls in 2009, users posted more on their walls and sent fewer private messages, and the most privacy-sensitive users shared more content openly than before \citep{cavusoglu_assessing_2016}. Recipient choice may work the same way for controversial content. It does not remove the social cost of sharing, but it lets the sender choose who could see and react to the content, which can make the cost seem manageable. Importantly, the implications of audience curation as a platform affordance may be different for users with high vs low FOI and WTSC dispositions.

Curation is also an endogenous process, and this shapes how it can be studied. Under audience curation, the audience is chosen, and may be chosen differently by people who differ in their sensitivity to disapproval. High- and low-sensitivity users are then not deciding whether to share with the same audience, and a difference in their sharing reflects the audiences they have assembled as much as the other factors like the dispositions themselves or the platforms they use. The audience is an outcome of the same dispositions whose association with sharing we observe. Under our design WTSC and FOI are not assigned, but rather they are measured and respondents named their own messaging recipients after seeing the claim. Testing curation causally would require experiments that vary recipient choice directly. We instead follow the logic of observable implications \citep{king_designing_1994} and derive, below, the traces curation should leave if it is truly the underlying mechanism.

\subsection{Echo Chambers}

Audience curation should be distinguished from echo chambers. Research on echo chambers concerns exposure: how network formation, selective exposure, and algorithmic filtering shape the information users receive \citep{kitchens_understanding_2020}. Audience curation concerns transmission: whom users choose to send a particular claim to. The two can produce similar-looking outcomes. If users high in WTSC and FOI send claims to people who share their reading of them, the result would resemble belief homophily. Our account, however, studies the sender's choice of recipients rather than the information environment recipients are exposed to.

Echo chamber and audience curation also differ in motive. Echo chamber accounts explain the sorting by a preference for congenial information, or by algorithms that rank content. Curation is driven by the anticipated social cost of being seen sharing a specific piece of content. Audience curation is entirely about protecting one's standing with others, whereas echo chamber motives also include protection of one's beliefs. This also explains why the dispositions that matter are WTSC and FOI, which are social, rather than a taste for confirmation.

Finally, echo chambers raise concern about what users come to believe. Curation raises concern about where content travels. Content sent to selected recipients leaves public view, so people who might contest it can't see it, and platforms and fact-checkers have a harder time observing it.

\subsection{Research Hypotheses}

We begin at the level of the message. IS research on content propagation shows that what users share depends on the reactions content provokes as well as on the content itself. For political content, emotional reactions such as amusement shape whether users share it \citep{mullins_content_2026}. Our interest is in the disagreement content may provoke in those who receive it. If anticipated disagreement restrains expression, controversial content that invites disagreement should be shared less, consistent with the spiral of silence. We vary this through two randomized attributes, partisanship and plausibility, which change a claim's implications and its credibility respectively (see Experiment Design).

\refstepcounter{hyp}
\begin{subhyp}
Partisan claims will elicit lower sharing intentions than nonpartisan claims, and implausible claims lower sharing intentions than plausible claims.
\end{subhyp}

The disagreement a claim may provoke depends on who receives it. Broad, open spaces such as SNS expose a post to a large and mixed audience, collapsing contexts that users otherwise keep apart \citep{marwick_i_2011}, whereas messaging apps let users address a single person or a small group. If anticipated disagreement shapes where users share, controversial content should be directed to narrower audiences.

\begin{subhyp}
Respondents will direct partisan and implausible claims to narrower audiences rather than broad, open spaces such as SNS.
\end{subhyp}

At the level of the person, the spiral of silence and audience curation make opposing predictions. On the one hand, the spiral of silence predicts that those most sensitive to disagreement and exclusion will be the most likely to withhold controversial claims:

\refstepcounter{hyp}
\begin{subhyp}
WTSC and FOI will be negatively associated with intentions to share controversial claims.
\end{subhyp}

On the other hand, audience curation predicts the opposite. Socially sensitive users have the strongest reason to curate, because the costs of disagreement weigh most heavily on them. Once they have assembled a receptive audience, the risk that drives the spiral of silence largely goes away. In fact, sharing may carry a social benefit the theory does not consider: the same claim that would cost a sender credibility before one audience can signal belonging before another. For people who fear exclusion, passing a claim to a receptive group can affirm their place in it. Spiral-of-silence research offers a precedent. In face-to-face settings, people high in fear of isolation spoke up less than others among peers who disagreed with them, but more among like-minded peers \citep{chan_reluctance_2018}. Thus, in competition with H2a:

\begin{subhyp}
WTSC and FOI will be positively associated with intentions to share controversial claims.
\end{subhyp}

Support for H2b would be consistent with the curation account but would not by itself establish it, because curation is not observed and other mechanisms may generate the same increase in sharing. Instead we look for implications we expect to observe if curation was indeed the underlying mechanism. We hypothesize four such observable implications: in how the audience appears to the sender, in who it includes, in what it believes, and in how much the message itself matters.

The first concerns how an audience appears to the person addressing it. A chosen audience is a familiar one. Curation selects recipients whose reactions a sender can anticipate, and that predictability removes the uncertainty that makes a controversial claim risky to share. Socially sensitive users should therefore describe their audiences as easier to read and manage:

\begin{hyp}
WTSC and FOI will be positively associated with perceived audience predictability, and perceived control over the audience's reactions.
\end{hyp}

The second concerns who is in the audience. Strong ties, relationships marked by time, intimacy, and reciprocity \citep{granovetter_strength_1973}, are those whose reactions a sender knows best. Colleagues and acquaintances are supplied by circumstance, and as weak ties they are more likely to connect the sender to circles with different views \citep{granovetter_strength_1973}. If socially sensitive users curate, their audience composition should consist disproportionately of strong ties like family or close friends:

\begin{hyp}
WTSC and FOI will be positively associated with the share of strong ties such as family in the audiences respondents name, and negatively associated with the presence of weak ties such as colleagues and acquaintances.
\end{hyp}

The third concerns what the audience thinks. Curation is a way of managing the cost of disagreement, and the most reliable way to avoid being contradicted about contested content is to address people who already share one's own view of it. Users reluctant to voice an unpopular opinion, and afraid of exclusion for holding one, would normally refrain from sharing controversial content. But if they do, the view of a claim they attribute to their audience should track their own view of it more closely. As noted above, the resulting pattern would resemble belief homophily but would arise from the sender's choice of recipients, and in particular we expect a stronger homophily for users more sensitive to social exclusion.

\begin{hyp}
The association between respondents' own assessment of a claim and the assessment they attribute to their audience will be stronger among respondents higher in WTSC and FOI.
\end{hyp}

The fourth concerns the message itself. If curation settles the social risk of sharing before the content is even seen, the properties of the message should carry less weight in sharing decisions of respondents who have curated their audience. Related IS evidence points the same way: in an experiment on news sharing, perceived political alignment with one's peers weakened the link between credibility judgments and sharing intentions \citep{turel_biased_2021}. Sharing decisions of socially sensitive users would then depend less on the content characteristics:

\begin{hyp}
The associations of claim partisanship and plausibility with sharing intentions will be weaker among respondents higher in WTSC and FOI.
\end{hyp}

Support for H3--H6 would show that socially sensitive users address safer and more homophilous audiences. It would not directly show these audiences came about through intentional curation. Platforms may assemble such audiences for the socially sensitive users by recommending safer connections. Under this alternative mechanism, these users would share more nevertheless, but not because they have carefully curated safer audiences. We can address this alternative mechanism, because a platform driven mechanism may be true for SNS, but it cannot account for patterns in the messaging apps. If H3, H4, and H6 hold on MIM, the higher WTSC and FOI respondents chose closer and more predictable recipients to share this content with, and recommendation cannot be the whole explanation. Messaging services deliver content only to the recipients a sender addresses and do not extend or select that audience algorithmically, as recommendation-driven feeds do.

An alternative mechanism may question the act of curation. Socially sensitive users may live in more homogeneous social environments, so that any audience available to them is generally safer, but not because they have selected them. Support for H3--H6 on SNS would be consistent with this account, because an SNS audience is in place before the content appears, and its homogeneity may reflect either conscious choice or the environment a user lives in. On MIM, by contrast, respondents explicitly choose a recipient after seeing the content. If H3, H4, and H6 hold on MIM, H4 in particular, then respondents higher in WTSC and FOI chose closer and safer recipients for that content. This would provide at least some evidence of a conscious choice of audience, consistent with the curation account. It would not establish that these respondents passed over riskier recipients, since their pool of potential recipients may already consist mostly of close and like-minded contacts. Our design does not observe that pool and so cannot fully separate the two explanations, a limitation we return to later.

\section{Experiment Design}

We test our account using a factorial survey experiment fielded in India, Pakistan, and Nigeria. Each respondent viewed a single news-like claim and reported how likely they would be to share it. Before seeing the message, respondents selected the mobile instant messenger (MIM) and the social networking service (SNS) they used most, and later questions referred to those platforms by name. The two platforms differ in how the audience was determined. On SNS, the audience was already in place and consisted of the respondent's existing contacts. On MIM, the audience was chosen. After seeing the message, respondents named the individual and the group on their MIM with whom they would be most likely to share it. The MIM audience is thus a choice made with this message in mind, whereas the SNS audience existed before it. Sharing intention was asked separately for each platform on a five-point Likert scale, first for SNS and then for the MIM recipient they preferred.

\begin{figure}[t]
\centering
\includegraphics[width=\textwidth]{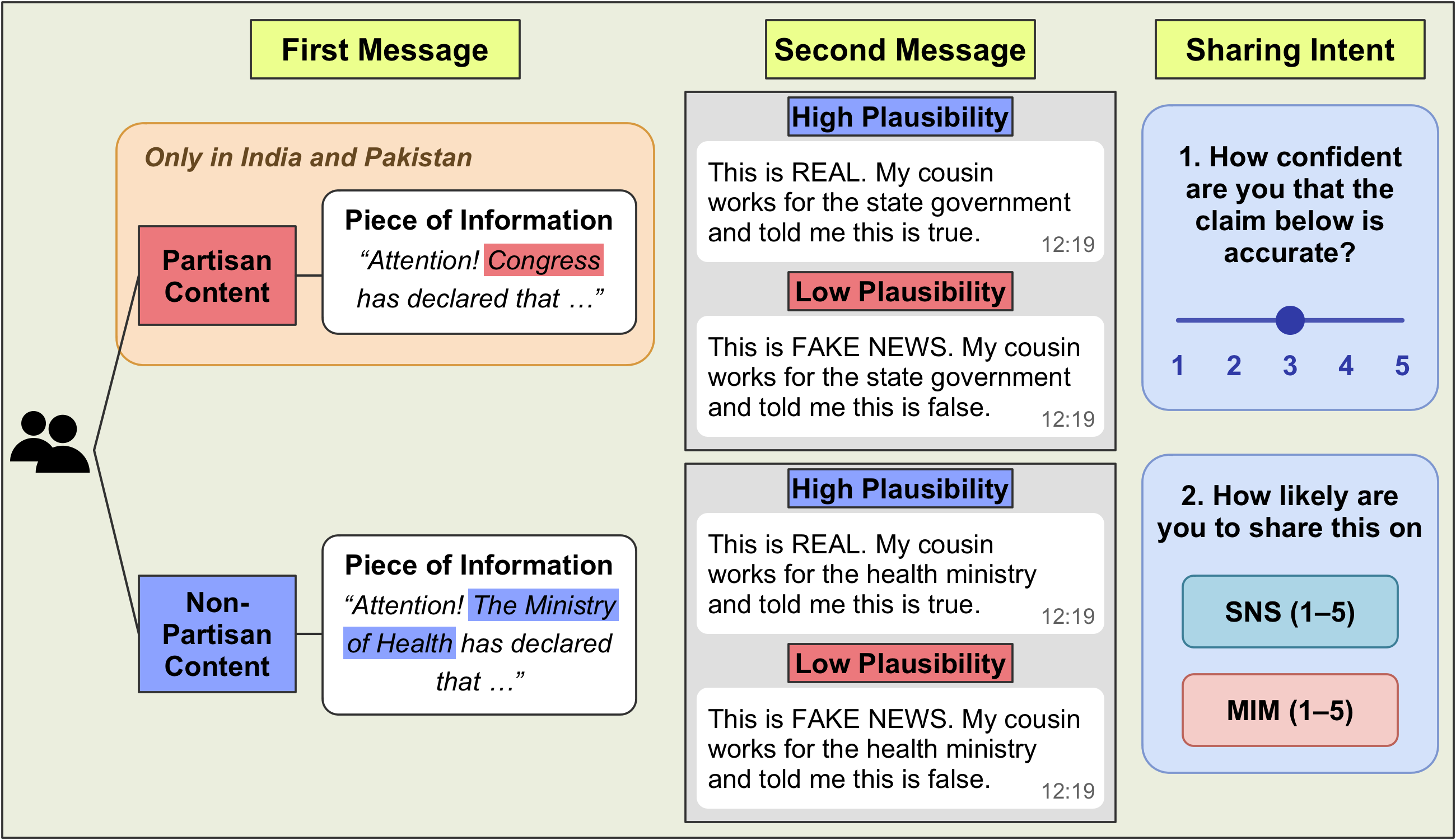}
\figcap{\textbf{Figure 1.} Study Design Schematic. First randomization determines the subject of the content and the second varies its plausibility. Participants then rate their sharing intention and their accuracy perception.}
\end{figure}

Figure 1 summarizes the randomized survey design with example messages from India. Messages were adapted from controversial claims that had circulated in each country, and their partisanship and plausibility were randomized independently in a between-subjects factorial design. In India and Pakistan, the message was either partisan or non-partisan, while in Nigeria all messages were non-partisan. In the partisan conditions, the message attributed a hostile plan to the political side the respondent opposed, identified earlier through party feeling thermometers in India and a question on support for the then-governing PTI in Pakistan. The non-partisan message warned of a fictitious disease.

To vary plausibility, each claim was followed by an informal second message in the same thread that either vouched for it or dismissed it. This follow-up mirrors how claims are endorsed or questioned in everyday messaging, and the claim itself was worded identically in both conditions. Sharing a dismissed claim exposes the sender to correction or criticism. Together, the two randomizations target the two sources of controversy defined earlier, with partisan and implausible claims expected to be more controversial than non-partisan and plausible ones. The full set of India stimuli appears in Table A3.

\section{Method}

\subsection{Data}

Of 3,049 respondents recruited, the analytic sample comprises 2,740 respondents, with 988 in India, 906 in Pakistan, and 846 in Nigeria. Two screening items asked respondents to confirm that the MIM contacts they named were real. Respondents who failed these screens are excluded from the analytic sample (Appendix A1). The median respondent took 24.4 minutes to complete the survey. Each respondent contributes one MIM and one SNS observation. Some respondents did not report how often they discuss politics on their SNS, so the regression samples contain 2,740 MIM and 2,671 SNS observations (5,411 in total). The robustness subsample is described in Appendix B and sample descriptives are included in Appendix A2.

Mean sharing intention is highest in India (3.72 on the five-point scale), followed by Pakistan (3.32) and Nigeria (3.06). Respondents in India also report more frequent political discussion (3.78, compared with 2.77 in Pakistan and 2.66 in Nigeria) and higher mean agreement with the willingness-to-self-censor and fear-of-isolation items. Because both dispositions are standardized within country, these level differences do not enter the disposition estimates.

\subsection{Measures}

Our primary outcome is the sharing intention. After reading the message, respondents rated how likely they would be to share it on their most-used SNS and MIM separately, each on a five-point scale from ``Not at all likely'' to ``Very likely.'' The two ratings refer to different audiences. The SNS question concerned sharing with the respondent's contacts on that platform as a whole. For MIM, before the sharing questions but after seeing the message, respondents named the individual and the group on their most-used MIM with whom they would be most likely to share the message, and then indicated which of the two they would prefer as a recipient. The MIM sharing question was asked about that preferred recipient. Respondents were also asked where they would share the message if they had to choose one of the named MIM individual, the named MIM group, or their SNS.

Immediately after exposure to the message, respondents rated the claim's accuracy on a five-point scale (from ``Definitely inaccurate'' to ``Definitely accurate''). This perception measure serves both as a manipulation check and, in the analyses below, as a measure of how respondents themselves judged the claim, which we treat as endogenous.

Our central variables are two dispositions drawn from the spiral of silence theory. Fear of isolation (FOI) was measured with a five-item scale capturing sensitivity to social exclusion. Willingness to self-censor (WTSC) was measured with an eight-item scale capturing the tendency to withhold opinions in the face of anticipated disagreement. A sample WTSC item reads, ``It is difficult for me to express my opinion if I think others won't agree with what I say''. A sample FOI item reads, ``One of the worst things that could happen to me is to be excluded by people I know.'' All items were rated on five-point scales from ``Strongly disagree'' (1) to ``Strongly agree'' (5). Two of the eight WTSC items are reverse-worded and we recode them so that higher values indicate greater self-censorship and also use them in a robustness check for acquiescence (Appendix B). All 13 items appear in Appendix A4.

We create a composite measure of each disposition: items were standardized (z-scored) within country and then averaged over constituent items, and the resulting average was standardized again. Coefficients on these variables should be read as the change in the outcome associated with a one standard deviation increase in the disposition.

Respondents also described the audience they had in mind on each platform. Two audience perception statements were rated on a five-point agree-disagree scale. The first measures the legibility of the audience (``I can predict how my Facebook friends would react to the message''), and the second measures perceived influence over what happens next (``If I shared the message, I would be able to control the reactions of my Facebook friends''), with MIM versions naming the chosen contact or group. Each respondent answered both items for the MIM audience and for the SNS audience.

Respondents also listed the kinds of people in each audience with a check-all-that-apply item, asked separately for each platform, choosing among friends, family, romantic partner, work colleagues, schoolmates, neighbors, members of a peer group (e.g., church, charity organization), acquaintances, strangers, and other. For the SNS audience and for MIM groups, they reported what percentage of the audience were close personal relationships, defined as someone ``very dear to you,'' such as a close friend, family member, or romantic partner. For a named MIM individual, the parallel item asked how strongly they agreed that the individual is very dear to them; we code it 1 if they agreed or strongly agreed and 0 otherwise, so that the strong-tie share ranges from 0 to 1 on both platforms. Finally, respondents estimated each audience's view of the message. For their SNS audience and MIM groups, they answered ``What percentage of your Facebook friends would think the message below is accurate?'' on a 0-100 scale, while the expected agreement of a MIM individual was measured on a five-point scale.

\subsection{Analysis}

We organize the two observations per respondent into a stacked dataset with one row per respondent-platform pair and a binary platform indicator (1 = SNS, 0 = MIM). Unless noted otherwise, our models are OLS regressions on this stacked data, with sharing intention on its five-point scale. Because the two rows belonging to a respondent are not independent, standard errors are cluster-robust at the respondent level in every stacked model, and pooled models add country fixed effects. Appendix Table B1 repeats the test of each hypothesis with a logit model, which does not treat the ordered categories of the outcome as equally spaced, and the conclusions are similar, apart from weaker support for H6 on sharing intention.

Our main specifications control for the platform indicator and for the frequency of political discussion on the platform (1 to 5). This item was asked separately for each platform, so the MIM row carries MIM discussion frequency and the SNS row carries SNS discussion frequency. We include it because habitual political talk plausibly drives both a respondent's dispositions and their willingness to share news-style claims.

\section{Results}

\subsection{Partisan messages go to narrower audiences, and partisan and implausible messages are shared less (H1a, H1b)}

Figure 2 tests H1a and reports the average treatment effect of each content manipulation on sharing intention, by platform. When pooling countries with country fixed effects and controlling for political discussion frequency, the implausible message lowers average sharing intention by 0.125 points on MIM (p = 0.009) and 0.098 points on SNS (p = 0.045). Making the message partisan lowers it by 0.170 points on MIM (p = 0.002) and 0.215 points on SNS (p $<$ 0.001). The country-level estimates are also negative, except for the implausible message in Pakistan, though several are under-powered.

\begin{figure}[t]
\centering
\includegraphics[width=0.49\textwidth]{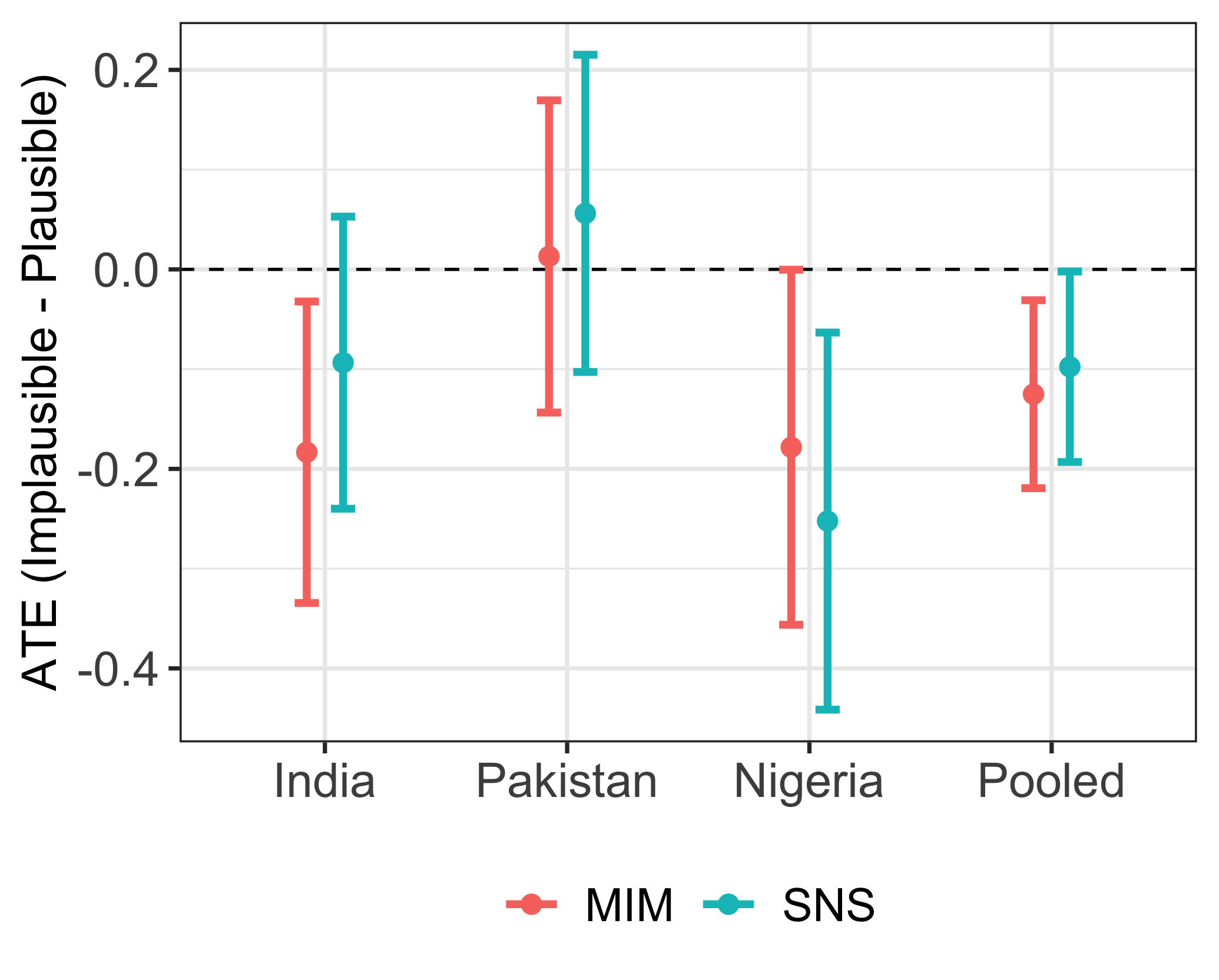}\hfill
\includegraphics[width=0.49\textwidth]{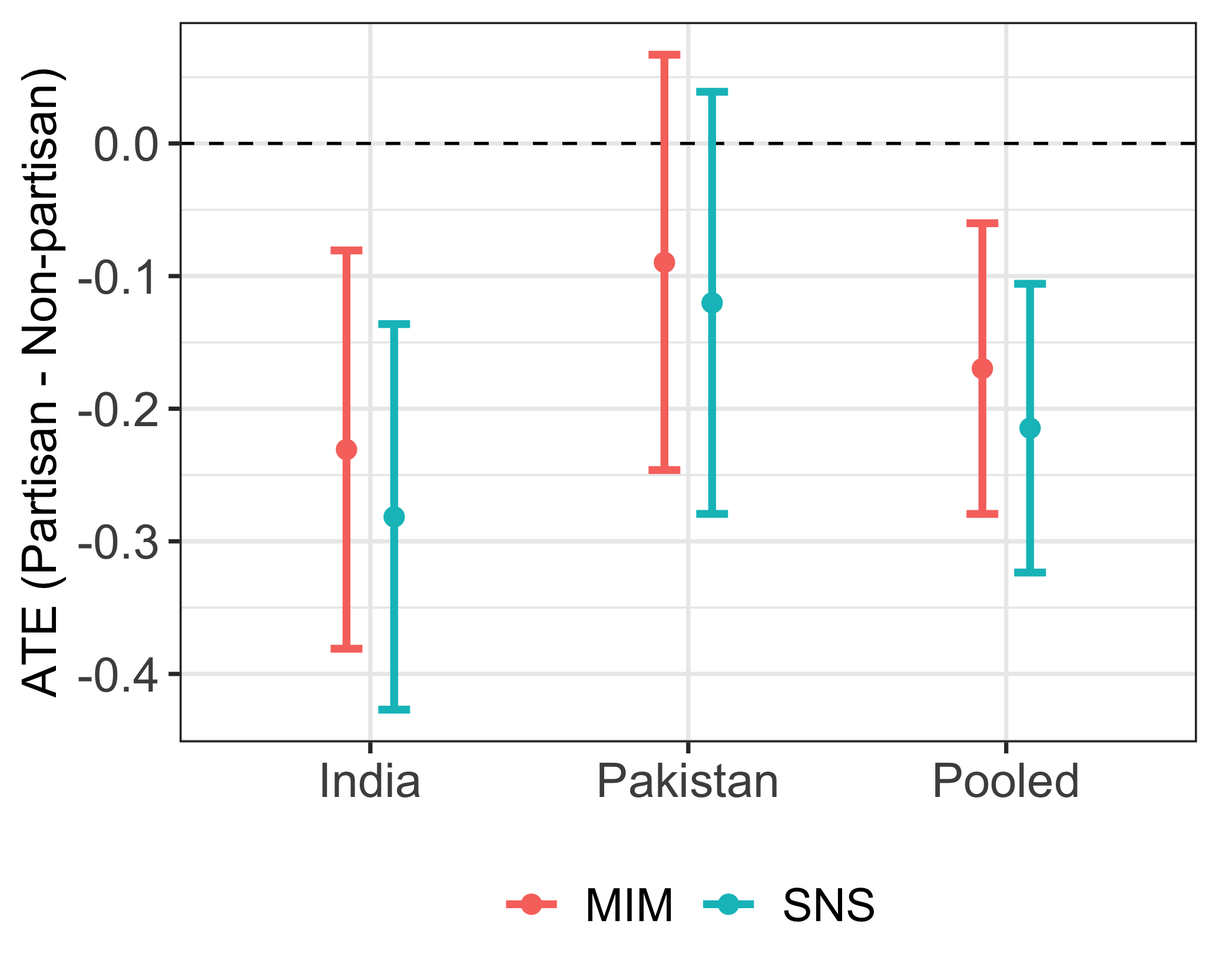}
\figcap{\textbf{Figure 2.} Average treatment effects of the randomized message manipulations on sharing intention, by platform. Estimates are shown separately for India, Pakistan, and Nigeria, and pooled across countries. Sharing intention is the five-point rating and bars correspond to 95\% confidence intervals. The partisan manipulation was fielded only in India and Pakistan, so its pooled estimate excludes Nigeria. All estimates control for political discussion frequency, and pooled estimates add country fixed effects.}
\end{figure}

These effects are modest partly because the manipulation moved perceptions only modestly, with the randomized implausible assignment correlating with perceived inaccuracy at only 0.10 to 0.22 across countries. Respondents' own perceptions are far more strongly related to sharing, with a one-point increase in perceived inaccuracy associated with a 0.331-point decrease in sharing intention on MIM and 0.285 on SNS (p $<$ 0.0001). Because perceived inaccuracy is not randomized, this association cannot be given a causal interpretation, but it suggests that the experimental estimates understate how much the plausibility of a message matters. The full set of treatment effects by country and platform, together with the perceived-inaccuracy estimates, appears in Table C1.

We test H1b with the question asking where respondents would share the message if they had to pick one of the named MIM individual, the named MIM group, or their SNS (Section 4.2). In India and Pakistan, where the partisan manipulation was fielded, the partisan message lowered the probability of choosing SNS by 4.1 percentage points (p = 0.029) and of choosing the group by 5.2 points (p = 0.016), and raised the probability of choosing the individual by 9.3 points (p $<$ 0.001; Table 1).

\begin{table}[t]
{\small\setlength{\tabcolsep}{4.5pt}\renewenvironment{table}[1][]{\centering}{\par}\begin{table}[H]\centering
\resizebox{\ifdim\width>\textwidth \textwidth\else \width\fi}{!}{%
\begin{tabular}{|l|c|c|c|c|}
\hline
\multicolumn{5}{|l|}{\cellcolor{black}\textcolor{white}{\textbf{Table 1. Message Attributes and the Audience Chosen}}} \\
\hline
 & \textbf{India} & \textbf{Pakistan} & \textbf{Nigeria} & \textbf{Pooled} \\ \hline
 & (1) & (2) & (3) & (4) \\ \hline
\multicolumn{5}{|l|}{\textit{Panel A: Partisan message}} \\ \hline
\quad Chose the single individual & \makecell{$0.069^{*}$ \\ (0.032)} & \makecell{$0.119^{***}$ \\ (0.034)} & Not tested & \makecell{$0.093^{***}$ \\ (0.023)} \\ \hline
\quad Chose the group & \makecell{$-0.039$ \\ (0.030)} & \makecell{$-0.066^{*}$ \\ (0.031)} & Not tested & \makecell{$-0.052^{*}$ \\ (0.021)} \\ \hline
\quad Chose SNS & \makecell{$-0.030$ \\ (0.026)} & \makecell{$-0.053$ \\ (0.027)} & Not tested & \makecell{$-0.041^{*}$ \\ (0.019)} \\ \hline
\multicolumn{5}{|l|}{\textit{Panel B: Implausible message}} \\ \hline
\quad Chose the single individual & \makecell{$0.053$ \\ (0.032)} & \makecell{$-0.033$ \\ (0.034)} & \makecell{$0.013$ \\ (0.033)} & \makecell{$0.016$ \\ (0.019)} \\ \hline
\quad Chose the group & \makecell{$-0.023$ \\ (0.030)} & \makecell{$0.052$ \\ (0.031)} & \makecell{$-0.011$ \\ (0.035)} & \makecell{$0.003$ \\ (0.018)} \\ \hline
\quad Chose SNS & \makecell{$-0.030$ \\ (0.026)} & \makecell{$-0.019$ \\ (0.028)} & \makecell{$-0.003$ \\ (0.028)} & \makecell{$-0.019$ \\ (0.016)} \\ \hline
\multicolumn{5}{|l|}{\textit{Panel C: Perceived inaccuracy}} \\ \hline
\quad Chose the single individual & \makecell{$0.030^{*}$ \\ (0.012)} & \makecell{$-0.010$ \\ (0.016)} & \makecell{$0.023$ \\ (0.014)} & \makecell{$0.017^{*}$ \\ (0.008)} \\ \hline
\quad Chose the group & \makecell{$-0.008$ \\ (0.011)} & \makecell{$-0.009$ \\ (0.015)} & \makecell{$0.000$ \\ (0.015)} & \makecell{$-0.007$ \\ (0.007)} \\ \hline
\quad Chose SNS & \makecell{$-0.021^{*}$ \\ (0.010)} & \makecell{$0.019$ \\ (0.013)} & \makecell{$-0.023$ \\ (0.012)} & \makecell{$-0.010$ \\ (0.006)} \\ \hline
Political discussion frequency (MIM and SNS) & Yes & Yes & Yes & Yes \\ \hline
\end{tabular}}
\end{table}
}
\note{\textbf{Table 1.} OLS with one row per respondent and robust standard errors. Each cell is a separate regression of a 0/1 indicator for the option chosen on the message attribute, controlling for political discussion frequency on both platforms. Pooled models add country fixed effects. Perceived inaccuracy is 6 minus the respondent's 1--5 accuracy rating. Respondents: n = 980 (India), 863 (Pakistan), 828 (Nigeria), 2,671 (pooled); the partisan message models exclude Nigeria (pooled n = 1,843). *p $<$ 0.05; **p $<$ 0.01; ***p $<$ 0.001.}
\end{table}

The shift toward the individual is significant in both countries (India 6.9 points, p = 0.030; Pakistan 11.9 points, p $<$ 0.001), while the decline in SNS is smaller and not significant in either country alone. Implausible messages moved respondents in the same direction. Compared with plausible messages, they were less likely to be shared on SNS in all three countries (by 3.0, 1.9, and 0.3 percentage points in India, Pakistan, and Nigeria, and 1.9 points pooled) and more likely to be sent to the single individual in India and Nigeria (Panel B of Table 1). However, these differences are small and not statistically significant, consistent with the modest shift the plausibility manipulation produced in perceived inaccuracy, as mentioned above for H1a. Respondents' own assessment of the message shows the same pattern more clearly (Panel C of Table 1), with each one-point increase in perceived inaccuracy raising the probability of choosing the individual by 1.7 percentage points (p = 0.032) and lowering the probability of choosing SNS by 1.0 point (p = 0.12). In India both associations are significant (3.0 points, p = 0.012, and 2.1 points, p = 0.028), and Nigeria shows the same pattern (2.3 points each, p = 0.10 and p = 0.06).

These results support H1a, with partisan and implausible messages each shared less. They also support H1b for partisan claims, with implausible and doubted claims moving in the same direction, toward the narrowest audience available. The results show that the experiment can detect suppression where it occurs, which matters for the person-level test that follows.

\begin{figure}[t]
\centering
\includegraphics[width=0.49\textwidth]{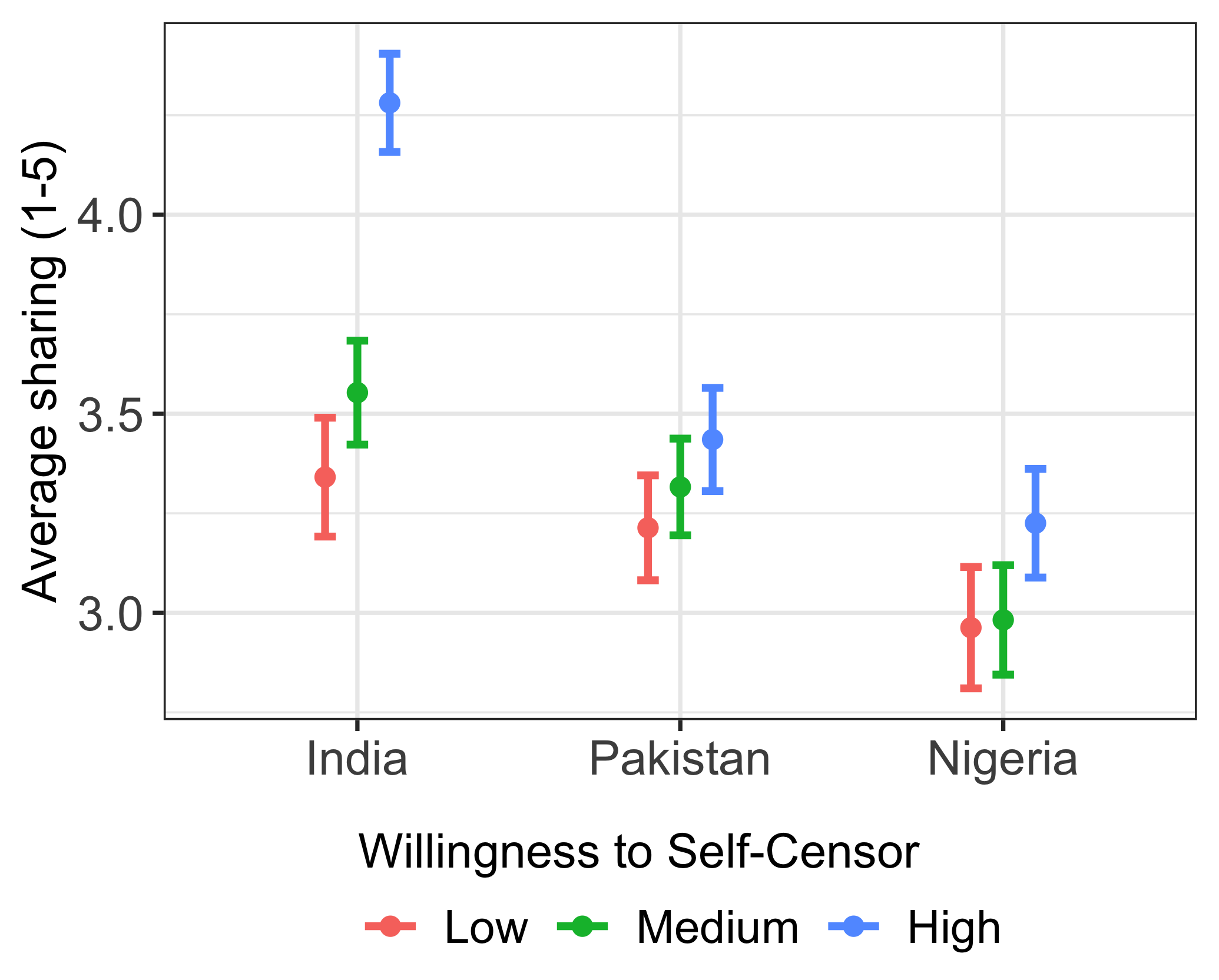}\hfill
\includegraphics[width=0.49\textwidth]{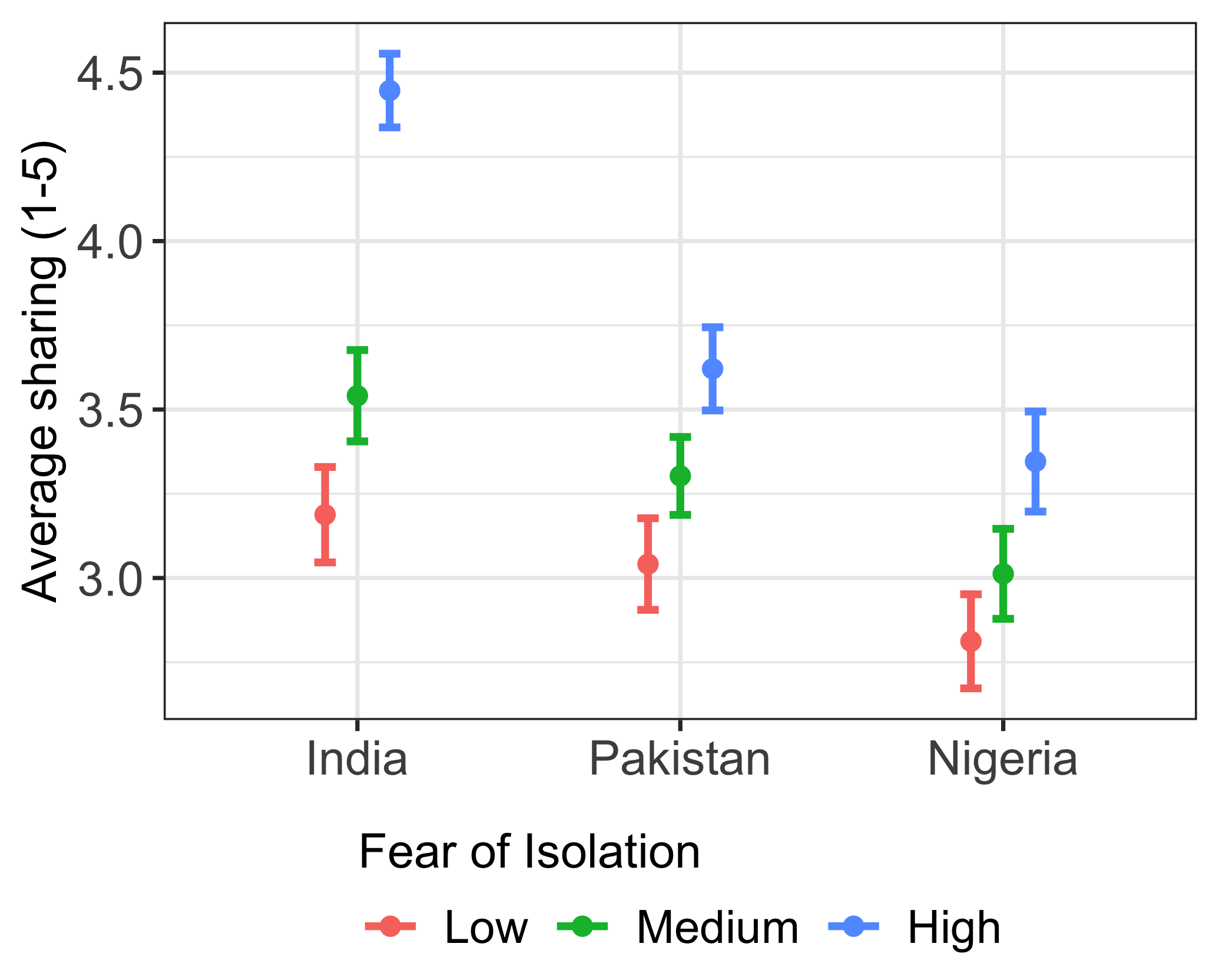}
\figcap{\textbf{Figure 3.} Mean sharing intention by willingness to self-censor (left) and fear of isolation (right) in India, Pakistan, and Nigeria. Within each country, respondents are divided into three equally sized bins on the relevant disposition. Sharing intention is the five-point rating. Vertical lines correspond to 95\% confidence intervals with cluster robust standard error across respondents.}
\end{figure}

\subsection{Sensitivity to social pressure predicts more sharing instead of less (H2b)}

Figure 3 shows unstratified mean sharing intention across levels of each disposition in each country, with respondents divided into three equally sized bins. The relationship runs upward in every panel: respondents in the top third of either disposition report higher sharing intentions than those in the bottom third, and the ordering of the three bins is monotonic.

Tables 2 and 3 estimate the same relationship in regression form and add the covariates described in Section 4.3. With political discussion frequency adjusted, a one standard deviation increase in willingness to self-censor is associated with a 0.06 to 0.21 point increase in sharing intention (p $<$ 0.0001 in India, p = 0.001 in Nigeria and p = 0.20 in Pakistan), and a one standard deviation increase in fear of isolation with a 0.17 to 0.27 point increase in sharing (p $<$ 0.0001 in all countries). The magnitude and sign of associations are stable as covariates are added, and hold when we restrict attention to messages that were partisan or implausible (Table B2).

The positive associations also hold among respondents who were themselves skeptical of the message, rating it definitely inaccurate, somewhat inaccurate, or not sure (Table B2). Both associations remain positive in every country and are significant at p $<$ 0.01 in all cases except willingness to self-censor in Pakistan (0.086, p = 0.10). Respondents high in these dispositions share more even when they doubt the content, which is the condition under which the spiral of silence most strongly predicts suppression.

Because both dispositions are measured with agree-disagree items, a positive association could reflect acquiescence rather than a genuine trait. We re-estimated the main models on the subsample of respondents whose answers to the regular and reverse-worded items differed by at least 0.5 points, which excludes those who agreed equally with both a statement and its negation (Appendix B). The fear of isolation associations, and the willingness to self-censor associations in India and Nigeria, remain positive and significant at p $<$ 0.01. The willingness to self-censor association in Pakistan, however, becomes weaker (0.011, p = 0.83; Table B2).

Taken together, these results support H2b instead of H2a. The spiral of silence predicts that respondents high in willingness to self-censor and fear of isolation should be the least likely to share a politically charged or doubtful message, yet they report higher sharing intentions in all three countries.

\begin{table}[t]
{\small\setlength{\tabcolsep}{4.5pt}\renewenvironment{table}[1][]{\centering}{\par}\begin{table}[H]\centering
\resizebox{\ifdim\width>\textwidth \textwidth\else \width\fi}{!}{%
\begin{tabular}{|l|c|c|c|c|c|c|}
\hline
\multicolumn{7}{|l|}{\cellcolor{black}\textcolor{white}{\textbf{Table 2. Willingness to Self-Censor and Sharing Intention}}} \\
\hline
 & \multicolumn{2}{c|}{\textbf{India (n = 1,968)}} & \multicolumn{2}{c|}{\textbf{Pakistan (n = 1,769)}} & \multicolumn{2}{c|}{\textbf{Nigeria (n = 1,674)}} \\ \hline
 & (1) & (2) & (3) & (4) & (5) & (6) \\ \hline
Willingness to self-censor & \makecell{$0.366^{***}$ \\ (0.044)} & \makecell{$0.211^{***}$ \\ (0.041)} & \makecell{$0.055$ \\ (0.045)} & \makecell{$0.055$ \\ (0.043)} & \makecell{$0.108^{*}$ \\ (0.044)} & \makecell{$0.139^{**}$ \\ (0.042)} \\ \hline
Platform (SNS = 1) & \makecell{$0.075^{***}$ \\ (0.022)} & \makecell{$0.100^{***}$ \\ (0.025)} & \makecell{$0.093^{**}$ \\ (0.032)} & \makecell{$0.081^{*}$ \\ (0.033)} & \makecell{$-0.980^{***}$ \\ (0.048)} & \makecell{$-0.932^{***}$ \\ (0.048)} \\ \hline
Political discussion frequency &  & \makecell{$0.497^{***}$ \\ (0.032)} &  & \makecell{$0.203^{***}$ \\ (0.036)} &  & \makecell{$0.308^{***}$ \\ (0.033)} \\ \hline
\end{tabular}}
\end{table}
}
\note{\textbf{Table 2.} The relationship between willingness to self-censor in z-scale and sharing intention. OLS on the stacked person-by-platform data with sharing intention coded 1-5 and standard errors clustered at the respondent level. Within each country, the first column includes only the platform indicator and the second adds political discussion frequency. *p $<$ 0.05; **p $<$ 0.01; ***p $<$ 0.001.}
\end{table}

\begin{table}[t]
{\small\setlength{\tabcolsep}{4.5pt}\renewenvironment{table}[1][]{\centering}{\par}\begin{table}[H]\centering
\resizebox{\ifdim\width>\textwidth \textwidth\else \width\fi}{!}{%
\begin{tabular}{|l|c|c|c|c|c|c|}
\hline
\multicolumn{7}{|l|}{\cellcolor{black}\textcolor{white}{\textbf{Table 3. Fear of Isolation and Sharing Intention}}} \\
\hline
 & \multicolumn{2}{c|}{\textbf{India (n = 1,968)}} & \multicolumn{2}{c|}{\textbf{Pakistan (n = 1,769)}} & \multicolumn{2}{c|}{\textbf{Nigeria (n = 1,674)}} \\ \hline
 & (1) & (2) & (3) & (4) & (5) & (6) \\ \hline
Fear of isolation & \makecell{$0.482^{***}$ \\ (0.043)} & \makecell{$0.267^{***}$ \\ (0.042)} & \makecell{$0.199^{***}$ \\ (0.042)} & \makecell{$0.171^{***}$ \\ (0.042)} & \makecell{$0.238^{***}$ \\ (0.043)} & \makecell{$0.215^{***}$ \\ (0.042)} \\ \hline
Platform (SNS = 1) & \makecell{$0.073^{**}$ \\ (0.022)} & \makecell{$0.097^{***}$ \\ (0.025)} & \makecell{$0.094^{**}$ \\ (0.032)} & \makecell{$0.083^{*}$ \\ (0.032)} & \makecell{$-0.981^{***}$ \\ (0.047)} & \makecell{$-0.938^{***}$ \\ (0.047)} \\ \hline
Political discussion frequency &  & \makecell{$0.455^{***}$ \\ (0.035)} &  & \makecell{$0.181^{***}$ \\ (0.036)} &  & \makecell{$0.283^{***}$ \\ (0.033)} \\ \hline
\end{tabular}}
\end{table}
}
\note{\textbf{Table 3.} The relationship between fear of isolation in z-scale and sharing intention. Models and samples are identical to Table 2, with fear of isolation replacing willingness to self-censor. *p $<$ 0.05; **p $<$ 0.01; ***p $<$ 0.001.}
\end{table}

The following sections test the four observable implications of the audience curation account, concerning how the audience appears to the respondent (H3), who it includes (H4), what it believes (H5), and how much the message itself matters (H6).

\begin{figure}[t]
\centering
\includegraphics[width=0.49\textwidth]{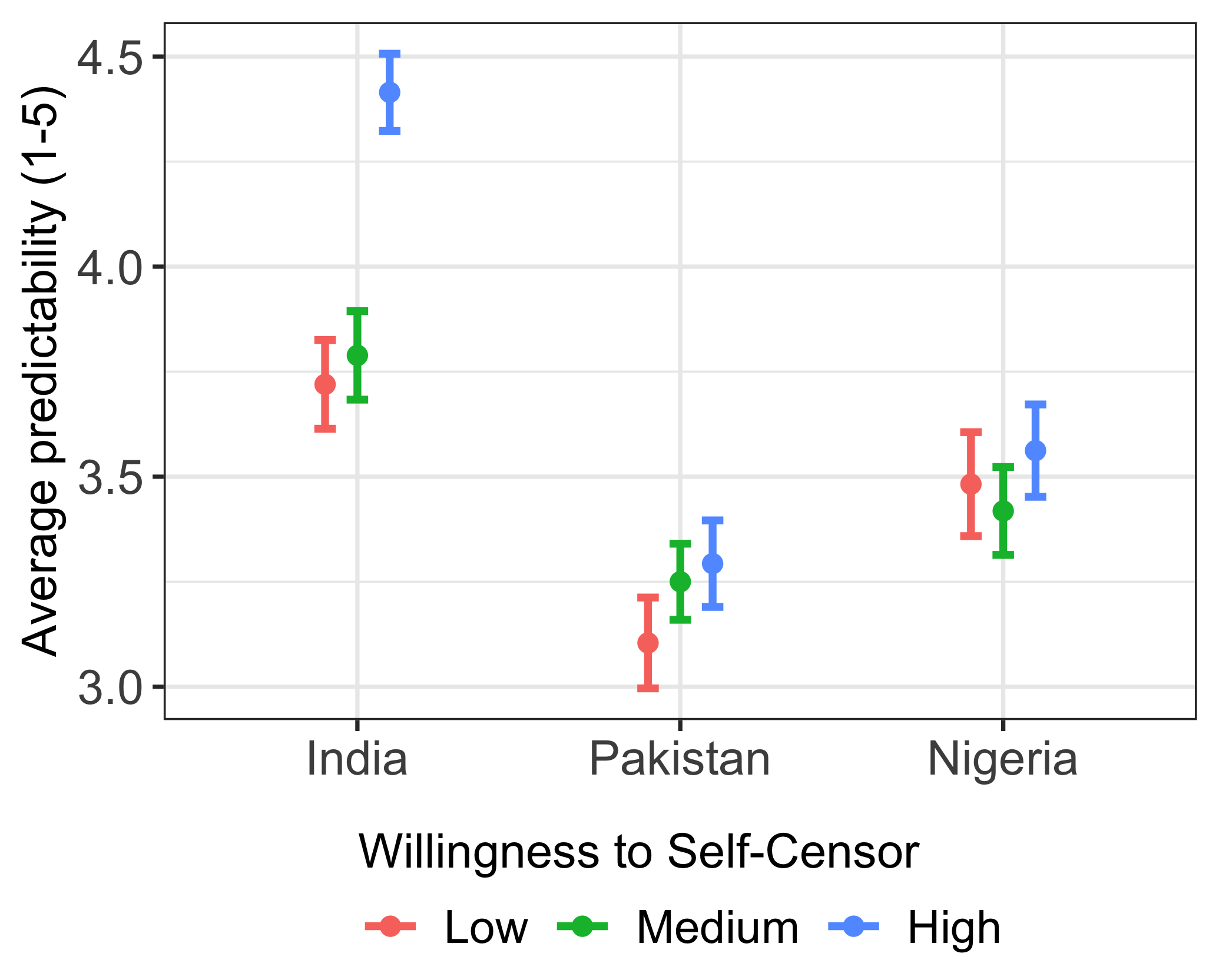}\hfill
\includegraphics[width=0.49\textwidth]{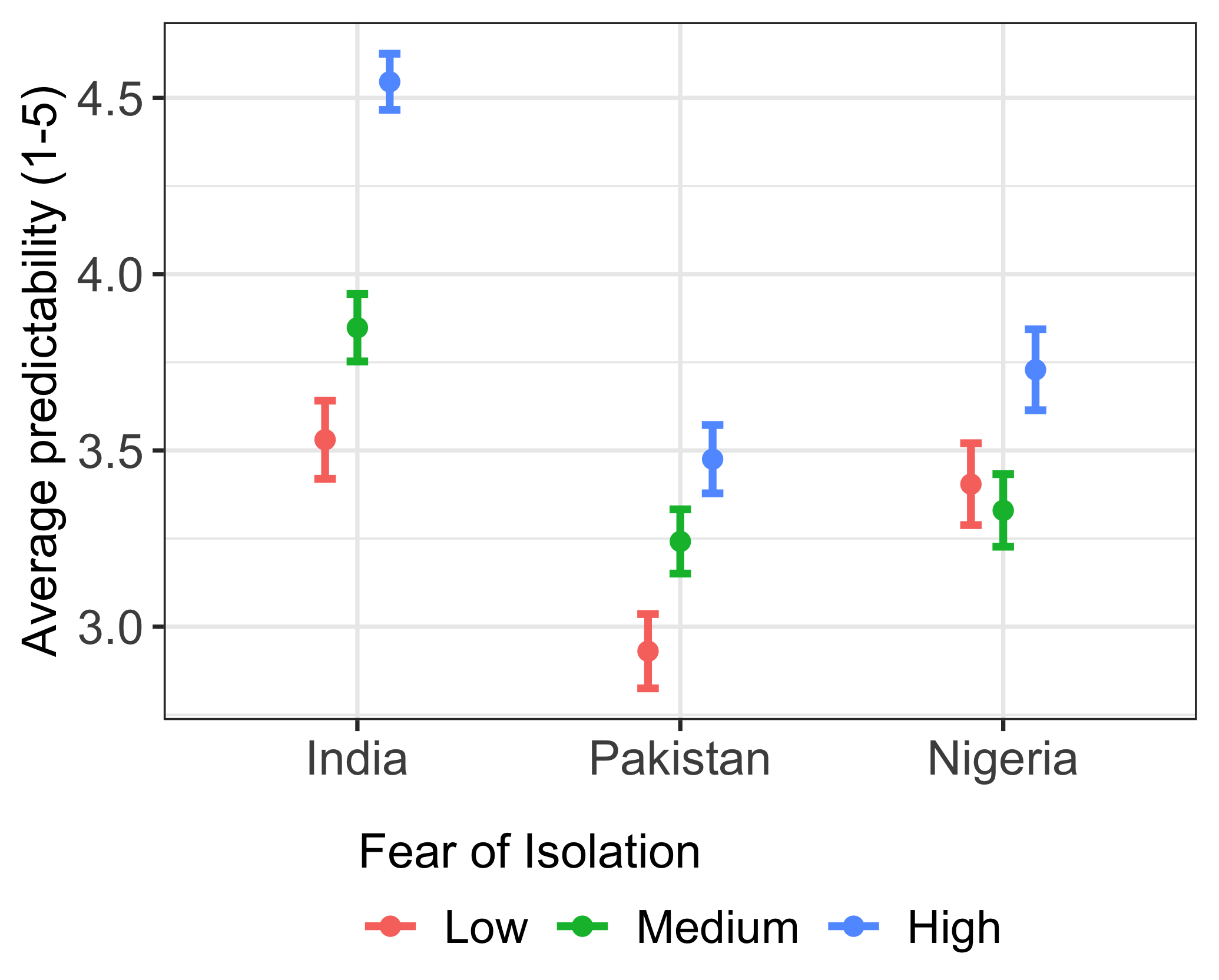}\\[6pt]
\includegraphics[width=0.49\textwidth]{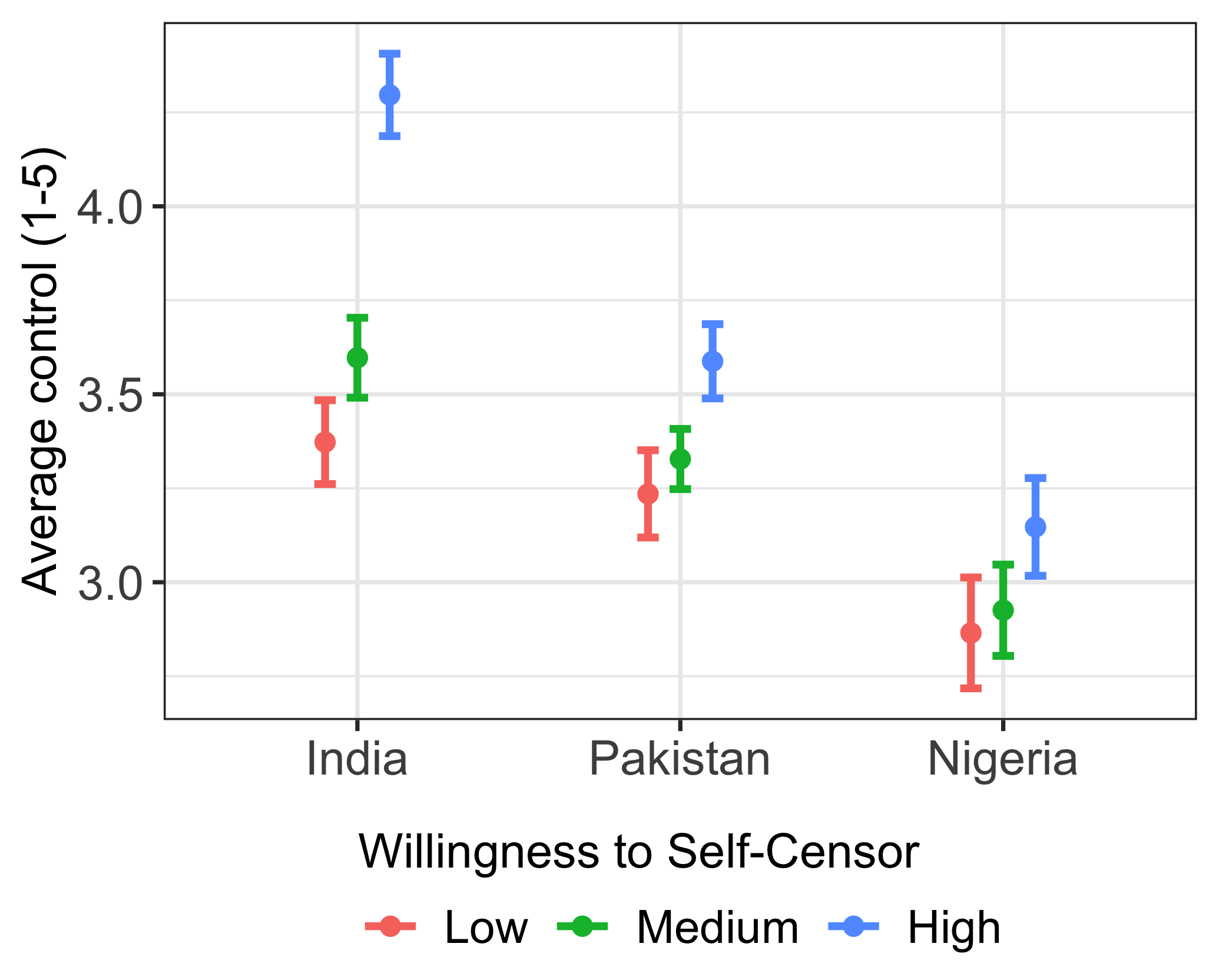}\hfill
\includegraphics[width=0.49\textwidth]{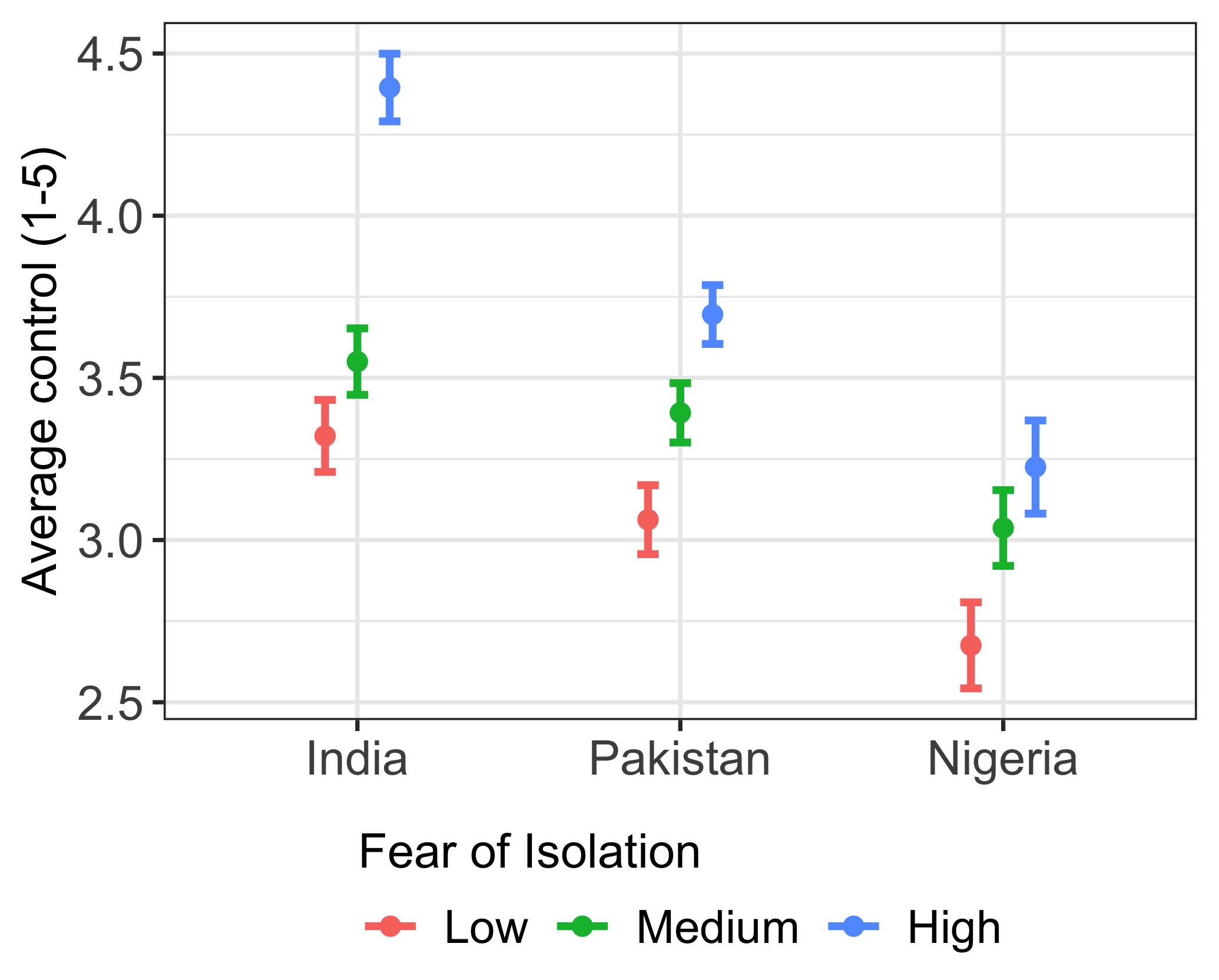}
\figcap{\textbf{Figure 4.} Mean audience predictability (top row) and perceived control over the audience's reaction (bottom row) by willingness to self-censor (left column) and fear of isolation (right column), in India, Pakistan, and Nigeria. Within each country, respondents are divided into three equally sized bins on the relevant disposition. Both perceptions are five-point agree--disagree ratings, and bars pool the MIM and SNS observations. Vertical lines are 95\% confidence intervals from standard errors clustered at the respondent level.}
\end{figure}

\subsection{Socially sensitive respondents perceive their audiences as more predictable and controllable (H3)}

We regress the two audience perceptions (Section 4.2) on each disposition, using the same controls as in Section 5.2.

\begin{table}[t]
{\small\setlength{\tabcolsep}{4.5pt}\renewenvironment{table}[1][]{\centering}{\par}\begin{table}[H]\centering
\resizebox{\ifdim\width>\textwidth \textwidth\else \width\fi}{!}{%
\begin{tabular}{|l|c|c|}
\hline
\multicolumn{3}{|l|}{\cellcolor{black}\textcolor{white}{\textbf{Table 4. Willingness to Self-Censor and Audience Perceptions}}} \\
\hline
 & \textbf{Predictability} & \textbf{Control} \\ \hline
 & (1) & (2) \\ \hline
\multicolumn{3}{|l|}{\textit{Panel A: India (n = 1,968)}} \\ \hline
\quad Willingness to self-censor & \makecell{$0.100^{***}$ \\ (0.029)} & \makecell{$0.193^{***}$ \\ (0.034)} \\ \hline
\quad Platform (SNS = 1) & \makecell{$-0.192^{***}$ \\ (0.035)} & \makecell{$-0.191^{***}$ \\ (0.038)} \\ \hline
\quad Political discussion frequency & \makecell{$0.403^{***}$ \\ (0.026)} & \makecell{$0.449^{***}$ \\ (0.027)} \\ \hline
\multicolumn{3}{|l|}{\textit{Panel B: Pakistan (n = 1,769)}} \\ \hline
\quad Willingness to self-censor & \makecell{$0.038$ \\ (0.034)} & \makecell{$0.142^{***}$ \\ (0.036)} \\ \hline
\quad Platform (SNS = 1) & \makecell{$-0.094^{*}$ \\ (0.041)} & \makecell{$-0.258^{***}$ \\ (0.040)} \\ \hline
\quad Political discussion frequency & \makecell{$0.208^{***}$ \\ (0.028)} & \makecell{$0.226^{***}$ \\ (0.027)} \\ \hline
\multicolumn{3}{|l|}{\textit{Panel C: Nigeria (n = 1,674)}} \\ \hline
\quad Willingness to self-censor & \makecell{$0.070$ \\ (0.036)} & \makecell{$0.158^{***}$ \\ (0.043)} \\ \hline
\quad Platform (SNS = 1) & \makecell{$-0.329^{***}$ \\ (0.050)} & \makecell{$-0.341^{***}$ \\ (0.048)} \\ \hline
\quad Political discussion frequency & \makecell{$0.098^{**}$ \\ (0.030)} & \makecell{$0.199^{***}$ \\ (0.033)} \\ \hline
\end{tabular}}
\end{table}
}
\note{\textbf{Table 4.} The relationship between willingness to self-censor in z-scale and two audience perceptions across India, Pakistan, and Nigeria. Each column is a separate OLS regression on the stacked person-by-platform data, with the perception coded 1-5, and standard errors clustered at the respondent level. *p $<$ 0.05; **p $<$ 0.01; ***p $<$ 0.001.}
\end{table}

\begin{table}[t]
{\small\setlength{\tabcolsep}{4.5pt}\renewenvironment{table}[1][]{\centering}{\par}\begin{table}[H]\centering
\resizebox{\ifdim\width>\textwidth \textwidth\else \width\fi}{!}{%
\begin{tabular}{|l|c|c|}
\hline
\multicolumn{3}{|l|}{\cellcolor{black}\textcolor{white}{\textbf{Table 5. Fear of Isolation and Audience Perceptions}}} \\
\hline
 & \textbf{Predictability} & \textbf{Control} \\ \hline
 & (1) & (2) \\ \hline
\multicolumn{3}{|l|}{\textit{Panel A: India (n = 1,968)}} \\ \hline
\quad Fear of isolation & \makecell{$0.219^{***}$ \\ (0.033)} & \makecell{$0.230^{***}$ \\ (0.035)} \\ \hline
\quad Platform (SNS = 1) & \makecell{$-0.196^{***}$ \\ (0.035)} & \makecell{$-0.194^{***}$ \\ (0.037)} \\ \hline
\quad Political discussion frequency & \makecell{$0.353^{***}$ \\ (0.027)} & \makecell{$0.415^{***}$ \\ (0.029)} \\ \hline
\multicolumn{3}{|l|}{\textit{Panel B: Pakistan (n = 1,769)}} \\ \hline
\quad Fear of isolation & \makecell{$0.185^{***}$ \\ (0.033)} & \makecell{$0.216^{***}$ \\ (0.033)} \\ \hline
\quad Platform (SNS = 1) & \makecell{$-0.092^{*}$ \\ (0.041)} & \makecell{$-0.257^{***}$ \\ (0.040)} \\ \hline
\quad Political discussion frequency & \makecell{$0.184^{***}$ \\ (0.028)} & \makecell{$0.198^{***}$ \\ (0.027)} \\ \hline
\multicolumn{3}{|l|}{\textit{Panel C: Nigeria (n = 1,674)}} \\ \hline
\quad Fear of isolation & \makecell{$0.145^{***}$ \\ (0.036)} & \makecell{$0.253^{***}$ \\ (0.042)} \\ \hline
\quad Platform (SNS = 1) & \makecell{$-0.332^{***}$ \\ (0.050)} & \makecell{$-0.348^{***}$ \\ (0.047)} \\ \hline
\quad Political discussion frequency & \makecell{$0.082^{**}$ \\ (0.031)} & \makecell{$0.170^{***}$ \\ (0.033)} \\ \hline
\end{tabular}}
\end{table}
}
\note{\textbf{Table 5.} The relationship between fear of isolation in z-scale and two audience perceptions across India, Pakistan, and Nigeria. Each column is a separate OLS regression on the stacked person-by-platform data, with the perception coded 1-5, and standard errors clustered at the respondent level. *p $<$ 0.05; **p $<$ 0.01; ***p $<$ 0.001.}
\end{table}

Figure 4 shows unstratified mean predictability (top row) and perceived control (bottom row) across within-country tertiles of each disposition, pooling the MIM and SNS observations. The gradients run upward almost everywhere, with respondents in the top third of either disposition reporting that they understand their audience better and expect more influence over its reaction than respondents in the bottom third. Tables 4 and 5 estimate these gradients using the continuous dispositions. The willingness-to-self-censor coefficients in Table 4 are positive throughout and significant at p $<$ 0.05 except for predictability in Pakistan (0.038, p = 0.27) and in Nigeria (0.07, p = 0.05), the same two flat panels visible in the figure. A one standard deviation increase in fear of isolation is associated with a 0.15 to 0.25 point increase on the five-point perception scales (Table 5), and all of these coefficients are significant at p $<$ 0.005. These results also hold when we use only the MIM observations, where the respondent chooses the audience (Table B3, predictability and control rows).

In all three countries, respondents rated their SNS audience as less predictable and less controllable than their MIM audience (Tables 4 and 5). This suggests that these items capture something about the audience rather than a general tendency to answer agreeably. Overall, the results support H3 with almost all associations in the hypothesized direction.

\subsection{Socially sensitive respondents name audiences built from closer ties (H4)}

We estimate how audience composition (Section 4.2) varies with the two dispositions using three outcomes. The first is the strong-tie share, while the other two summarize the relationship roles. Of these, one is the fraction of family, romantic partner, and friend (likely strong tie) roles the respondent selected, while the other is the fraction of work colleague, acquaintance, and stranger (likely weak tie) roles the respondent selected. Their coefficients read as the average change in the fraction of roles named in that group per one standard deviation increase in the disposition. We leave neighbors, schoolmates, and peer-group members out of both groups because their strength and role are ambiguous and may be context dependent. We regress each outcome on each disposition separately for MIM (n = 2,740) and SNS (n = 2,573)\footnote{The SNS sample is smaller here because 98 Nigerian respondents did not report the strong-tie share of their SNS audience.}, pooling countries with country fixed effects, controlling for political discussion frequency on the platform. We adjust the 12 tests (2 dispositions per 2 platforms per 3 outcomes) using the Benjamini--Hochberg (BH) procedure \citep{benjamini_controlling_1995} and control the false discovery rate at 0.05. Figure 5 shows the results, and Appendix D reports them by country.

\begin{figure}[t]
\centering
\includegraphics[width=\textwidth]{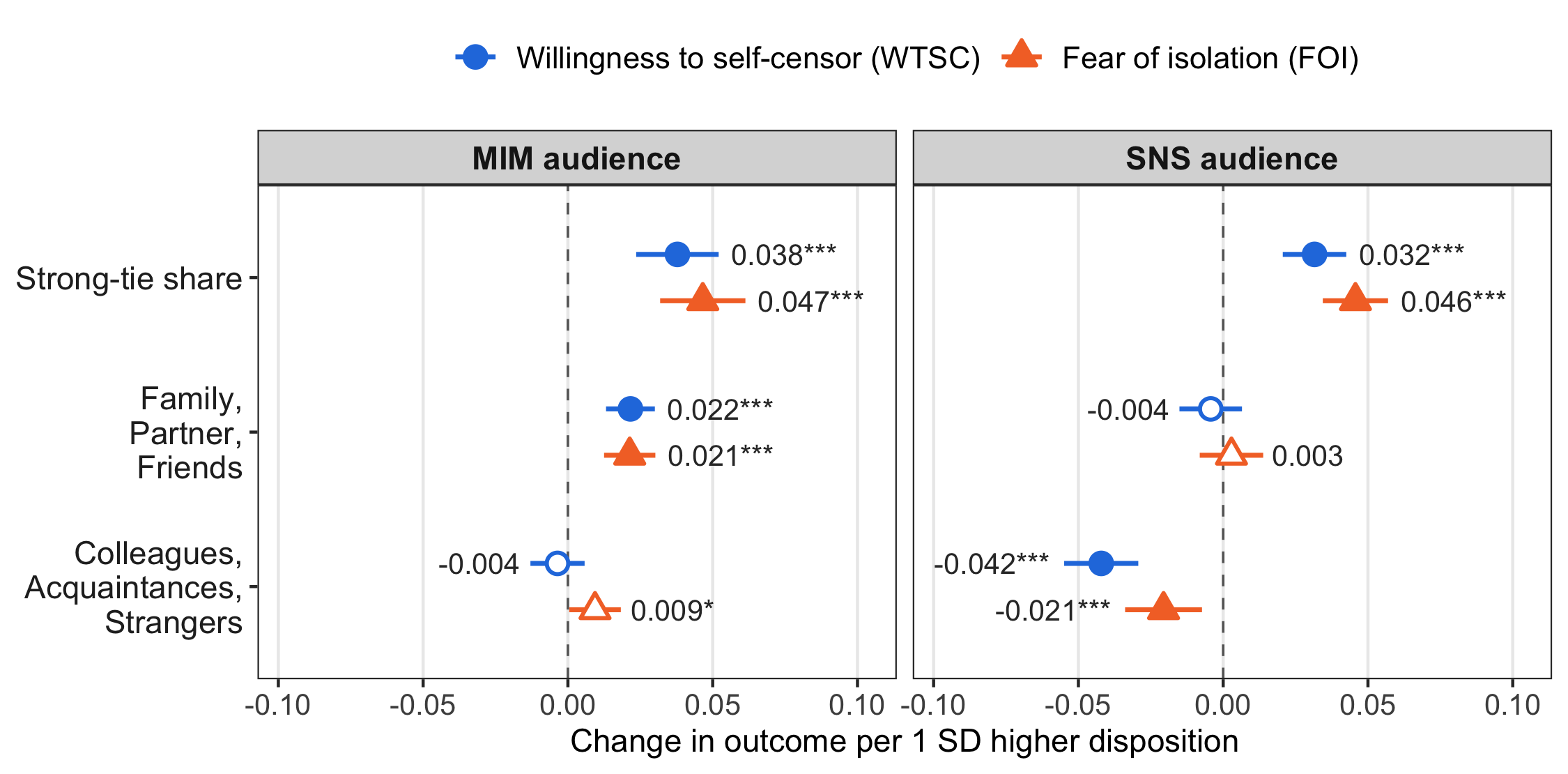}
\figcap{\textbf{Figure 5.} Audience composition by willingness to self-censor and fear of isolation, pooled across India, Pakistan, and Nigeria. Each point is the coefficient from a separate OLS regression of the row outcome on the standardized disposition, controlling for political discussion frequency on the platform and country fixed effects (MIM n = 2,740; SNS n = 2,573). The strong-tie share is the proportion of the audience who are close personal relationships; the role outcomes average 0/1 indicators for the roles listed. Bars are unadjusted 95\% confidence intervals. Filled markers are significant at a false discovery rate of 0.05 (Benjamini--Hochberg over the 12 tests); *, **, and *** mark false discovery rates of 0.10, 0.05, and 0.01.}
\end{figure}

The strong-tie share is the most robust result. Respondents who are reluctant to voice disagreement, or afraid of exclusion, describe closer audiences on both platforms. A one standard deviation increase in WTSC (FOI) is associated with a 0.038 (0.047) increase in the strong-tie share on MIM and a 0.032 (0.046) increase on SNS (all BH-adjusted p $<$ 0.001). The association is positive in every country on both platforms, except for WTSC on SNS in Pakistan, where it is close to zero (Table D1).

How audiences become closer depends on the platform. On MIM, audiences add romantic partners, friends and family ties since the average fraction of such roles rises by 2.2 percentage points with WTSC and 2.1 with FOI (both BH-adjusted p $<$ 0.001), with no detectable change on SNS. On SNS, audiences shed colleagues, strangers and acquaintances since the average fraction of naming such roles falls by 4.2 points with WTSC (BH-adjusted p $<$ 0.001) and 2.1 points with FOI (BH-adjusted p = 0.004). Overall, these results support H4, most clearly in India and Nigeria, with the share of strong ties as the most robust outcome on both platforms.

\begin{figure}[t]
\centering
\includegraphics[width=0.49\textwidth]{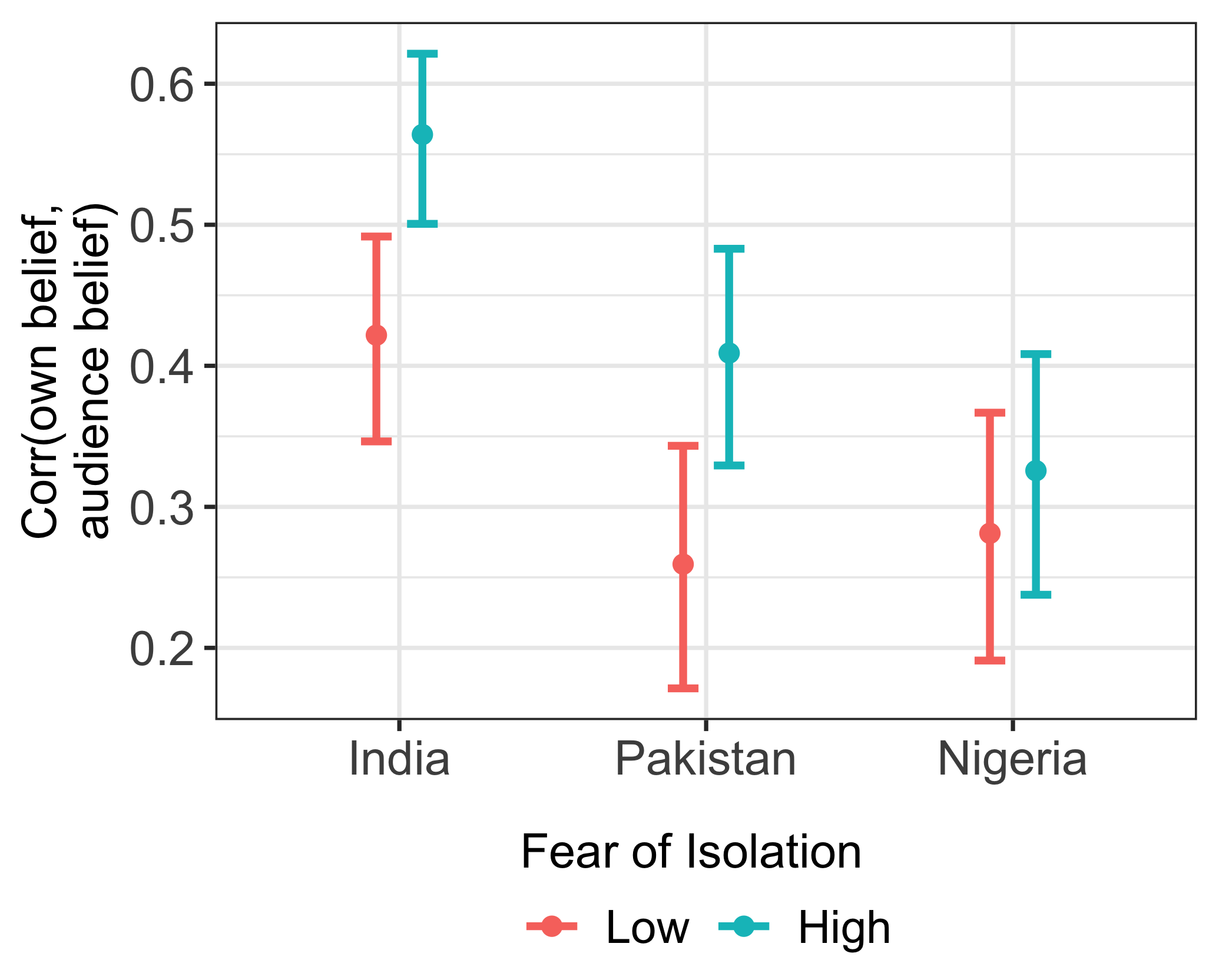}\hfill
\includegraphics[width=0.49\textwidth]{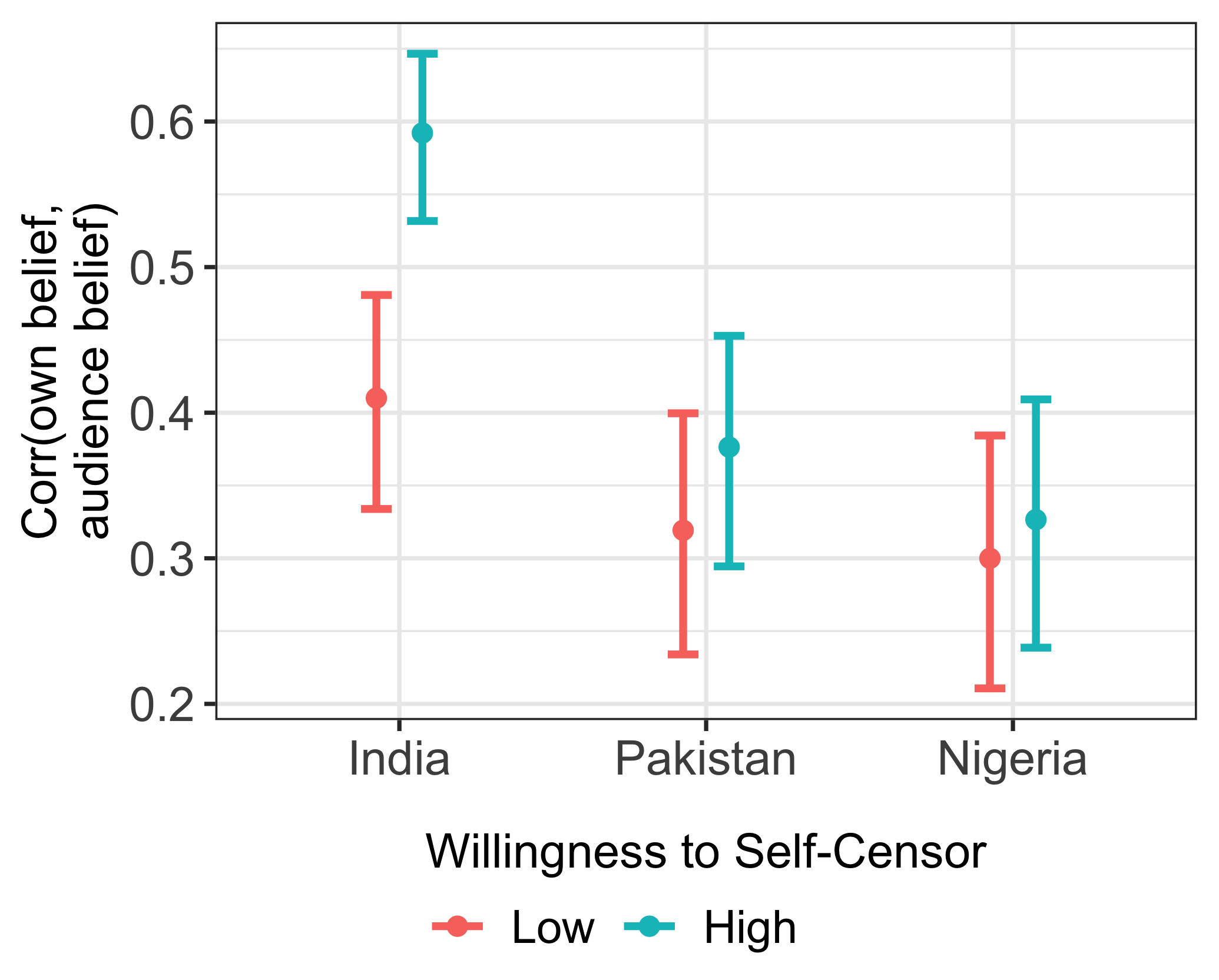}
\figcap{\textbf{Figure 6.} Correlation between a respondent's own accuracy rating of the message and the percentage of their SNS audience they expect to judge it accurate, by fear of isolation (left) and willingness to self-censor (right), in India, Pakistan, and Nigeria. Within each country, respondents are split at the median of the relevant disposition and the Pearson correlation is computed within each half. Vertical lines are 95\% confidence intervals.}
\end{figure}

\subsection{Socially sensitive respondents describe audiences that believe what they believe (H5)}

We study the association between each respondent’s own accuracy rating and the rating they attribute to their SNS audience (Section 4.2). The two judgments were elicited at different points in the survey and on different scales, and their correlation across respondents measures how closely a person's own assessment tracks the one they attribute to the people they would be speaking to. Figure 6 splits each disposition at its median and computes this correlation within each half. In every country the correlation is higher above the median than below it, for both fear of isolation and willingness to self-censor.

A median split discards most of the variation, so Table 6 also estimates how the correlation changes across the full range of each disposition, using sliding windows of respondents (see the table note). For fear of isolation, the slope is positive in all three countries and significant (p $<$ 0.01) in India and Pakistan, but not in Nigeria (p = 0.26). The pooled slope is 0.096 (SE = 0.024, p $<$ 0.001), so a one standard deviation increase in fear of isolation is associated with a 0.096 increase in the correlation between a respondent's own belief and the belief they attribute to their audience. Slopes are likewise positive in all three countries with willingness to self-censor as the moderator, but significant only in India (pooled slope 0.061, p = 0.023; Panel B of Table 6).

Together, these results suggest that respondents higher in WTSC and FOI expect their own view of the message to be shared more by their audiences. Because the measure is the belief respondents attribute to their audience rather than the audience's actual belief, the pattern may partly reflect projection, since it shows only that these respondents perceive their audiences as agreeing with them, not that their audiences do.

\begin{table}[t]
{\small\setlength{\tabcolsep}{4.5pt}\renewenvironment{table}[1][]{\centering}{\par}\begin{table}[H]\centering
\resizebox{\ifdim\width>\textwidth \textwidth\else \width\fi}{!}{%
\begin{tabular}{|l|c|c|c|c|c|c|}
\hline
\multicolumn{7}{|l|}{\cellcolor{black}\textcolor{white}{\textbf{Table 6. Change in Belief Homophily Across Each Disposition}}} \\
\hline
\textbf{Sample} & \textbf{Respondents} & \textbf{Lowest window $r$} & \textbf{Highest window $r$} & \textbf{Slope} & \textbf{SE} & \textbf{$p$-value} \\ \hline
\multicolumn{7}{|l|}{\textit{Panel A: Fear of isolation}} \\ \hline
India &   988 & 0.388 & 0.574 & 0.1078 & 0.0357 & 0.003 \\ \hline
Pakistan &   906 & 0.224 & 0.432 & 0.1252 & 0.0433 & 0.004 \\ \hline
Nigeria &   846 & 0.243 & 0.342 & 0.0522 & 0.0460 & 0.256 \\ \hline
Pooled & 2,740 &  &  & 0.0964 & 0.0236 & $<$0.001 \\ \hline
\multicolumn{7}{|l|}{\textit{Panel B: Willingness to self-censor}} \\ \hline
India &   988 & 0.364 & 0.589 & 0.1132 & 0.0376 & 0.003 \\ \hline
Pakistan &   906 & 0.307 & 0.383 & 0.0407 & 0.0520 & 0.434 \\ \hline
Nigeria &   846 & 0.304 & 0.366 & 0.0207 & 0.0456 & 0.650 \\ \hline
Pooled & 2,740 &  &  & 0.0607 & 0.0267 & 0.023 \\ \hline
\end{tabular}}
\end{table}
}
\note{\textbf{Table 6.} How the correlation between own accuracy assessment and expected SNS audience belief varies with fear of isolation (Panel A) and willingness to self-censor (Panel B). Within each country, respondents are sorted by the disposition and the Pearson correlation between the two judgments is computed in sliding windows of 400 respondents advancing in steps of 40; the reported slope comes from a regression of these local correlations on the mean of the disposition in each window. Standard errors are from 1,000 within-country bootstrap resamples of respondents, which account for the overlap between windows. The pooled estimate is the n-weighted average of the three country slopes.}
\end{table}

\subsection{Content attributes matter less for socially sensitive respondents (H6)}

H6 implies that the content effects documented in Figure 2 should shrink as WTSC and FOI rise, which in a regression means an interaction working against the main effect. Because partisan and implausible messages both lower sharing, H6 predicts a positive interaction for each. With the randomized manipulations, the estimated interactions carry the expected sign in almost all cases, but none is statistically distinguishable from zero (Table C2). This is not surprising, since detecting heterogeneity in a treatment effect requires considerably more data than detecting the effect itself, and our manipulations moved perceptions only modestly.

Respondents' own assessment of the message is far more strongly related to sharing, so substituting it for the assigned condition gives the test more power. Table 7 regresses sharing intention on perceived inaccuracy and its interaction with willingness to self-censor. With all countries pooled, perceived inaccuracy is associated with lower sharing, but this negative association weakens by 0.042 points (p = 0.011) for each standard deviation increase in WTSC. The country-level interactions all carry the same sign, though none reaches conventional significance (India p = 0.052, Nigeria p = 0.070, Pakistan p = 0.26). For fear of isolation, the pooled interaction is still in the same direction, but smaller (0.013) and not statistically significant (Panel B of Table C2).

\begin{table}[t]
{\small\setlength{\tabcolsep}{4.5pt}\renewenvironment{table}[1][]{\centering}{\par}\begin{table}[H]\centering
\resizebox{\ifdim\width>\textwidth \textwidth\else \width\fi}{!}{%
\begin{tabular}{|l|c|c|c|c|}
\hline
\multicolumn{5}{|l|}{\cellcolor{black}\textcolor{white}{\textbf{Table 7. Perceived Inaccuracy, Willingness to Self-Censor, and Sharing Intention}}} \\
\hline
 & \textbf{\makecell{India \\ (n = 1,968)}} & \textbf{\makecell{Pakistan \\ (n = 1,769)}} & \textbf{\makecell{Nigeria \\ (n = 1,674)}} & \textbf{\makecell{Pooled \\ (n = 5,411)}} \\ \hline
 & (1) & (2) & (3) & (4) \\ \hline
Perceived inaccuracy & \makecell{$-0.285^{***}$ \\ (0.028)} & \makecell{$-0.176^{***}$ \\ (0.037)} & \makecell{$-0.398^{***}$ \\ (0.034)} & \makecell{$-0.299^{***}$ \\ (0.018)} \\ \hline
Willingness to self-censor & \makecell{$0.119^{***}$ \\ (0.036)} & \makecell{$0.038$ \\ (0.041)} & \makecell{$0.084^{*}$ \\ (0.039)} & \makecell{$0.091^{***}$ \\ (0.022)} \\ \hline
Platform (SNS = 1) & \makecell{$0.095^{***}$ \\ (0.024)} & \makecell{$0.079^{*}$ \\ (0.032)} & \makecell{$-0.935^{***}$ \\ (0.047)} & \makecell{$-0.233^{***}$ \\ (0.022)} \\ \hline
Political discussion frequency & \makecell{$0.390^{***}$ \\ (0.035)} & \makecell{$0.178^{***}$ \\ (0.036)} & \makecell{$0.291^{***}$ \\ (0.031)} & \makecell{$0.298^{***}$ \\ (0.020)} \\ \hline
\makecell[l]{Perceived inaccuracy \\ $\times$ willingness to self-censor} & \makecell{$0.045$ \\ (0.023)} & \makecell{$0.038$ \\ (0.033)} & \makecell{$0.058$ \\ (0.032)} & \makecell{$0.042^{*}$ \\ (0.017)} \\ \hline
Country fixed effects & No & No & No & Yes \\ \hline
\end{tabular}}
\end{table}
}
\note{\textbf{Table 7.} The interaction between perceived inaccuracy and willingness to self-censor in predicting sharing intention, estimated separately for India, Pakistan, and Nigeria and pooled across countries with country fixed effects. OLS on the stacked person-by-platform data, with sharing intention and perceived inaccuracy (with higher values indicating more inaccurate), willingness to self-censor in z-scale, and standard errors clustered at the respondent level. Perceived inaccuracy is mean-centered within each estimation sample, so the willingness to self-censor coefficient is its association with sharing at the average level of perceived inaccuracy. The corresponding interactions for fear of isolation appear in Panel B of Table C2. Standard errors in parentheses. *p $<$ 0.05; **p $<$ 0.01; ***p $<$ 0.001.}
\end{table}

The choice of audience shows a similar pattern. Table 8 repeats the perceived inaccuracy analysis in Table 1 for choosing the single individual, where the shift was largest, and adds the interaction with each disposition (Panel A). Respondents who doubt a message are more likely to choose the single individual, but mainly those low in WTSC and FOI. A one-point increase in perceived inaccuracy is associated with a 3.7 percentage point higher probability of choosing the individual at one standard deviation below the mean of WTSC, but only 0.4 points at one standard deviation above it (Panel B; interaction p = 0.019). For FOI, the corresponding changes are 4.3 and $-$0.4 points (interaction p = 0.001). Both interactions have the same sign in all three countries, although only the FOI interaction in Pakistan is significant on its own (p = 0.004). The pooled interactions with the randomized partisan and implausible messages are not statistically significant (Table C3), so the shift toward the individual produced by partisan messages (Table 1) does not vary detectably with either disposition.

\begin{table}[t]
{\small\setlength{\tabcolsep}{4.5pt}\renewenvironment{table}[1][]{\centering}{\par}\begin{table}[H]\centering
\resizebox{\ifdim\width>\textwidth \textwidth\else \width\fi}{!}{%
\begin{tabular}{|l|c|c|c|c|}
\hline
\multicolumn{5}{|l|}{\cellcolor{black}\textcolor{white}{\textbf{Table 8. Perceived Inaccuracy, Dispositions, and Choosing the Single Individual}}} \\
\hline
 & \textbf{India} & \textbf{Pakistan} & \textbf{Nigeria} & \textbf{Pooled} \\ \hline
 & (1) & (2) & (3) & (4) \\ \hline
\multicolumn{5}{|l|}{\textit{Panel A: Interactions with willingness to self-censor and fear of isolation}} \\ \hline
\quad Perceived inaccuracy $\times$ willingness to self-censor & \makecell{$-0.019$ \\ (0.011)} & \makecell{$-0.017$ \\ (0.014)} & \makecell{$-0.013$ \\ (0.013)} & \makecell{$-0.016^{*}$ \\ (0.007)} \\ \hline
\quad Perceived inaccuracy $\times$ fear of isolation & \makecell{$-0.020$ \\ (0.010)} & \makecell{$-0.042^{**}$ \\ (0.014)} & \makecell{$-0.013$ \\ (0.013)} & \makecell{$-0.023^{**}$ \\ (0.007)} \\ \hline
\multicolumn{5}{|l|}{\textit{Panel B: Perceived inaccuracy and choosing the single individual, by level of the disposition}} \\ \hline
\quad Low willingness to self-censor (1 SD below mean) & \makecell{$0.053^{**}$ \\ (0.017)} & \makecell{$0.009$ \\ (0.020)} & \makecell{$0.039^{*}$ \\ (0.019)} & \makecell{$0.037^{***}$ \\ (0.011)} \\ \hline
\quad High willingness to self-censor (1 SD above mean) & \makecell{$0.015$ \\ (0.015)} & \makecell{$-0.025$ \\ (0.022)} & \makecell{$0.012$ \\ (0.020)} & \makecell{$0.004$ \\ (0.010)} \\ \hline
\quad Low fear of isolation (1 SD below mean) & \makecell{$0.052^{**}$ \\ (0.017)} & \makecell{$0.034$ \\ (0.022)} & \makecell{$0.036$ \\ (0.021)} & \makecell{$0.043^{***}$ \\ (0.011)} \\ \hline
\quad High fear of isolation (1 SD above mean) & \makecell{$0.013$ \\ (0.015)} & \makecell{$-0.050^{*}$ \\ (0.021)} & \makecell{$0.011$ \\ (0.018)} & \makecell{$-0.004$ \\ (0.010)} \\ \hline
\end{tabular}}
\end{table}
}
\note{\textbf{Table 8.} OLS regressions of a 0/1 indicator for choosing the single individual, rather than the group or SNS, on perceived inaccuracy, the disposition, and their product, with one row per respondent and robust standard errors in parentheses. Each disposition is entered in a separate model. Panel A reports the interaction terms. Panel B reports the coefficient on perceived inaccuracy from the same models at one standard deviation below and above the mean of the disposition. All models control for political discussion frequency on both platforms, and pooled models add country fixed effects. Perceived inaccuracy is 6 minus the respondent's 1--5 accuracy rating. Respondents: n = 980 (India), 863 (Pakistan), 828 (Nigeria), 2,671 (pooled). *p $<$ 0.05; **p $<$ 0.01; ***p $<$ 0.001.}
\end{table}

These results give H6 partial support. If socially sensitive respondents have already curated their audience, the message should matter less to them. This holds for perceived inaccuracy, which reduces sharing less at higher WTSC and shifts the choice of audience less at higher WTSC and FOI. Two factors limit this support. Perceived inaccuracy is endogenous rather than randomized, so these interactions are not causal estimates. The pooled interactions with the randomized attributes are not distinguishable from zero.

\section{Discussion}

\subsection{Summary of findings}

This study examined whether sensitivity to social disapproval is associated with less sharing of controversial content, as the spiral of silence predicts, or with greater sharing when users can address receptive audiences. Across India, Pakistan, and Nigeria, controversial messages elicited lower sharing intentions. At the individual level, however, respondents higher in willingness to self-censor (WTSC) and fear of isolation (FOI) generally reported greater intentions to share. Audience curation may explain this pattern, because choosing one's audience can lower the social risk of sharing controversial content.

Several patterns were consistent with our audience-curation account. Socially sensitive respondents generally described their audiences as more predictable and reported greater perceived control over their reactions. Their audiences contained a greater share of strong ties, and respondents' own accuracy judgments aligned more closely with those they attributed to their audiences. These findings support audience curation as a possible explanation for why sensitivity to social disapproval can accompany greater sharing.

\subsection{Contributions to theory}

Our first contribution is to distinguish the motive to avoid social disapproval from the behavioral response of remaining silent. The spiral of silence explains how anticipated disagreement and fear of isolation restrain expression \citep{noelle-neumann_spiral_1974,noelle-neumann_spiral_1984}. Our findings suggest that the relationship between this motive and expression may depend on whom users can address. Someone concerned about social exclusion may withhold a claim from colleagues while sharing it with sympathetic friends. Audience curation provides a potential boundary condition for the relationship between social sensitivity and silence, and platforms allow users to respond to anticipated disapproval by choosing recipients.

This account builds on research showing that audience controls can enable expression users would otherwise withhold \citep{sleeper_post_2013,taber_finsta_2020}. It also connects with evidence that people high in FOI speak less among disagreeing peers but more among like-minded peers \citep{chan_reluctance_2018}. We extend this reasoning to the relationship between individual dispositions and controversial sharing on digital platforms. Users high in WTSC and FOI have strong reasons to avoid disapproving audiences, but those same reasons may encourage them to seek receptive recipients. The positive associations we observe suggest that understanding expression requires examining both sensitivity to others' judgments and the audiences before whom those judgments are anticipated.

Our second contribution concerns the relationship between audience curation and echo chambers. Echo chamber research examines how selective exposure and algorithmic filtering lead to belief homophily \citep{kitchens_understanding_2020}. Our account, audience curation, offers another explanation for belief homophily focused on transmission: whom users choose to receive a particular piece of content and what social consequences they expect from those recipients. Circulation among like-minded people may partly reflect efforts to protect social standing, alongside preferences for congenial information. The patterns found in messaging audiences also indicate that recommendation-driven distribution cannot be the whole explanation for why socially sensitive users address closer audiences, since respondents selected the recipients they described.

\subsection{Implications for platforms}

Many platform interventions rely on reputational pressure. Public notes can lead authors to retract misleading posts, and visible credibility scores can reduce engagement with false ones \citep{gao_can_2026,prike_source-credibility_2024}. These interventions assume that the sender faces a diverse audience that may impose social costs. Our findings complicate that assumption. Respondents higher in WTSC and FOI, who should be easier to deter, reported greater intentions to share controversial content. Controversial messages were shared less, and partisan messages also shifted respondents' choice of recipient away from groups and public platforms and toward single individuals. Reputational pressure may therefore not only suppress some sharing but also redirect it toward safer and curated audiences, a possibility that future interventions should bear in mind.

The effect of these interventions may also depend on whose judgment they convey. Cues referencing users' own networks, combined with warnings, reduced sharing of misleading COVID-19 content \citep{jones_impact_2023}, and a crowdsourced ``misleading'' count was more effective when it reflected the judgments of the political in-group \citep{pretus_misleading_2024}. Trusted contacts can also make debunking more effective on WhatsApp \citep{pasquetto_social_2022}. By contrast, public corrections from other users increased subsequent sharing of lower-quality and more partisan content \citep{mosleh_perverse_2021}. These studies suggest that social judgment is more effective when it comes from people whose views the sender values. Our findings add a caution since more socially sensitive respondents reported closer audiences on both MIM and SNS, and SNS audiences whose views were closer to their own view of the content. Therefore, social signals from such curated audiences may improve sharing only when those audiences value accuracy and are willing to express it.

Audience controls present a design dilemma for platforms. They support privacy, protect vulnerable users, and enable communication appropriate to different contexts. At the same time, greater control over disclosure can also encourage more sharing, including among privacy-sensitive users \citep{brandimarte_misplaced_2013,cavusoglu_assessing_2016}. Our account suggests that these effects can extend to controversial expression while also allowing content to circulate among recipients unlikely to challenge them. Platforms could preserve users' choice of audience while supporting reflection when recipients are chosen, for example by showing public notes before content is forwarded. However, such notes may carry less weight with the users most concerned about disapproval. Among socially sensitive respondents, perceived inaccuracy was less strongly associated with lower sharing, so interventions that work by changing how accurate a message seems may influence them less.

These implications depend on how much control users have over their audience, and platforms are moving in two opposite directions. On one side, recommendation-driven feeds extend posts beyond an author's connections, weakening the link between a curated network and the audience that encounters its content \citep{narayanan_understanding_2023}. Users can try to regain control, as when women on Xiaohongshu use unrelated hashtags to keep posts away from male viewers \citep{wan_hashtag_2025}, but such control is indirect and uncertain. These feeds bring back the condition that the spiral of silence assumes, an audience the sender does not choose. In such settings, reputational interventions may work as intended, and social sensitivity may again predict silence. On the other side, interpersonal sharing is moving toward private messages. Instagram's head reported that more photos and videos are shared through direct messages than through ``stories'' or the feed \citep{kafka_instagram_2025}, and people who censor themselves politically on SNS are more likely to discuss politics on messaging apps \citep{valeriani_political_2018}. Here senders choose every recipient, which is the condition under which our account expects socially sensitive users to share more. Together, these trends could sort expression by social sensitivity. Public feeds would increasingly reflect the people least concerned about disapproval, while controversial content from those most concerned would circulate among private audiences unlikely to challenge it. Our study cannot test this prediction, but it does point to where audience curation is likely to matter most.

\subsection{Limitations}

Our design establishes the effects of randomized message attributes, but it does not establish that audience curation causes the positive associations between social sensitivity and sharing. WTSC and FOI were measured, and respondents selected their own messaging recipients after seeing the claim. Following the logic of observable implications, we examined patterns expected under the audience-curation account \citep{king_designing_1994}. The combination of greater sharing intentions, more predictable audiences, stronger ties, and closer alignment in attributed beliefs makes that account more credible, but other mechanisms remain possible. The results on MIM limit an explanation based entirely on platform recommendations, but they do not rule out that socially sensitive users may already live in more homogeneous social environments to begin with. Because we did not record respondents' full pool of potential MIM recipients, we cannot tell whether they passed over riskier contacts or mostly had close, like-minded ones. Experiments that vary whether senders can choose their recipients would test the curation mechanism directly. This does not, however, change the main finding that socially sensitive users report greater intentions to share controversial content.

Our measures are also self-reports from a single survey. Sharing intentions may differ from actual sharing, particularly because stating an intention carries none of the social cost of sharing. The dispositions and audience perceptions were measured with agreement scales, so acquiescence could inflate their associations, although the sharing results hold in a subsample screened for this tendency. WTSC and FOI were also measured after respondents saw the message. The partisan message slightly lowered reported FOI, but adjusting for the assigned message leaves the associations with sharing nearly unchanged. Finally, the alignment between respondents' accuracy judgments and those they attributed to their audiences may partly reflect projection, since we did not observe whether recipients agreed or would respond as expected. Likewise, greater predictability and perceived control do not demonstrate lower social costs.

The scope and strength of the evidence also varied. We found no detectable difference between MIM and SNS in the associations of WTSC and FOI with sharing intentions. However, SNS questions directed respondents toward their contacts, usually Facebook friends, and may have elicited a bounded imagined audience. Both settings involved familiar recipients, even though respondents described SNS audiences as less predictable and controllable. Modest platform differences may also have escaped detection. Neither setting captures recommendation-driven feeds, where senders cannot choose who sees their content, so our findings may not extend to them. Evidence also varied across dispositions and countries, with the WTSC association weakest in Pakistan and several audience patterns clearer in India and Nigeria. The randomized plausibility manipulation moved perceptions only modestly, and none of the interactions involving randomized message attributes was statistically distinguishable from zero. The weaker association between perceived inaccuracy and sharing at higher WTSC provides only partial support for H6, since perceived inaccuracy is endogenous.

\section{Conclusion}

This study asked whether people more sensitive to social disapproval share less controversial content, as the spiral of silence predicts, or more, on platforms where they can choose their audience. In a survey experiment in India, Pakistan, and Nigeria, we randomized the partisanship and plausibility of a message, then measured respondents' intentions to share it and the audiences they had in mind. At the message level, our results are consistent with the spiral of silence since controversial messages lowered sharing intentions and partisan messages shifted respondents' choice of recipient toward a single individual, suggesting that people respond to controversy by narrowing their audience as well as by sharing less. At the user level, however, respondents more concerned about social disapproval generally reported greater, not lower, intentions to share controversial content. They also described audiences that were more predictable and included a larger proportion of strong ties. Our account of ``audience curation'' as a platform affordance provides a potential explanation behind this reversal. When users can choose who receives their content, the motive to avoid disapproval may shape whom they address as well as whether they speak. For platform governance, this suggests that interventions relying on social disapproval may depend on whose judgment users face, and therefore on the affordances that let them choose. As public feeds weaken that choice and private messaging strengthens it, understanding controversial sharing will require attention to whom people share with as well as what they share.

\clearpage
\begingroup
\singlespacing
\bibliographystyle{apalike}
\bibliography{references}
\endgroup

\appsection{Appendix A. Sample, Stimuli, Measures}

This appendix documents the sample, experimental stimuli, and disposition measures described in the Experiment Design and Data sections.

\appsub{A1. Analytic Sample}

Of 3,049 respondents interviewed, 2,740 confirmed that the individual and group they named on their most-used MIM were real people and constitute the analytic sample. Each contributes one MIM and one SNS observation. SNS rows are fewer because some respondents did not report how often they discuss politics on their SNS. Table A1 reports the counts by country.

\begin{table}[ht]\centering
\textbf{Table A1. Analytic Sample}\\[4pt]
\begin{tabular}{|l|c|c|c|c|}
\hline
 & India & Pakistan & Nigeria & Total \\ \hline
Qualifying respondents & 988 & 906 & 846 & 2,740 \\ \hline
MIM observations & 988 & 906 & 846 & 2,740 \\ \hline
SNS observations & 980 & 863 & 828 & 2,671 \\ \hline
Stacked rows & 1,968 & 1,769 & 1,674 & 5,411 \\ \hline
\end{tabular}
\end{table}

\appsub{A2. Sample Descriptives}

Table A2 summarizes the analytic sample described in the Data section. It reports sample sizes, treatment assignment, and mean values of sharing intention, the two dispositions, and political discussion frequency, the control used throughout the Results.

\begin{table}[ht]\centering
\textbf{Table A2. Sample Descriptives}\\[4pt]
\begin{tabular}{|l|c|c|c|}
\hline
 & India & Pakistan & Nigeria \\ \hline
Sample size (post cleaning, with both platforms) & 1,976 & 1,812 & 1,692 \\ \hline
Plausibility treatment rows & 1,002 & 894 & 876 \\ \hline
Partisan content treatment rows & 974 & 902 & 0 \\ \hline
Mean sharing intention, MIM (1-5) & 3.69 (1.37) & 3.28 (1.22) & 3.55 (1.33) \\ \hline
Mean sharing intention, SNS (1-5) & 3.76 (1.34) & 3.36 (1.22) & 2.56 (1.47) \\ \hline
Mean WTSC, six regular items & 3.71 (0.93) & 3.36 (0.77) & 2.97 (0.92) \\ \hline
Mean WTSC, two reverse-worded items & 3.92 (0.92) & 3.45 (0.87) & 3.45 (0.99) \\ \hline
Mean FOI & 3.81 (0.93) & 3.32 (0.78) & 3.27 (1.01) \\ \hline
Mean Political Discussion Frequency & 3.78 (1.19) & 2.77 (1.09) & 2.66 (1.12) \\ \hline
\end{tabular}
\note{\textbf{Note:} Row counts are respondent-platform rows (two per respondent), including rows without political discussion frequency, so they exceed the regression samples in Table A1. Sharing is the mean 1--5 rating on each platform with standard deviation shown in parenthesis. The reverse-worded WTSC items are WTSC04 and WTSC08 as in Table A4. Political discussion frequency averages the MIM and SNS items. The partisan manipulation was not fielded in Nigeria.}
\end{table}

\appsub{A3. Stimulus Set (India)}

Figure 1 shows one example message from each content condition. Table A3 reproduces the full set of India stimuli, crossing partisanship and plausibility. Because plausibility was manipulated only through the follow-up message, the text of the claim is identical across the plausible and implausible columns.

\begin{table}[ht]\centering
\textbf{Table A3. Stimulus Set (India)}\\[4pt]
\begin{tabular}{|m{0.12\textwidth}|m{0.395\textwidth}|m{0.395\textwidth}|}
\hline
 & \textbf{Plausible} & \textbf{Implausible} \\ \hline
Partisan & \includegraphics[width=0.385\textwidth]{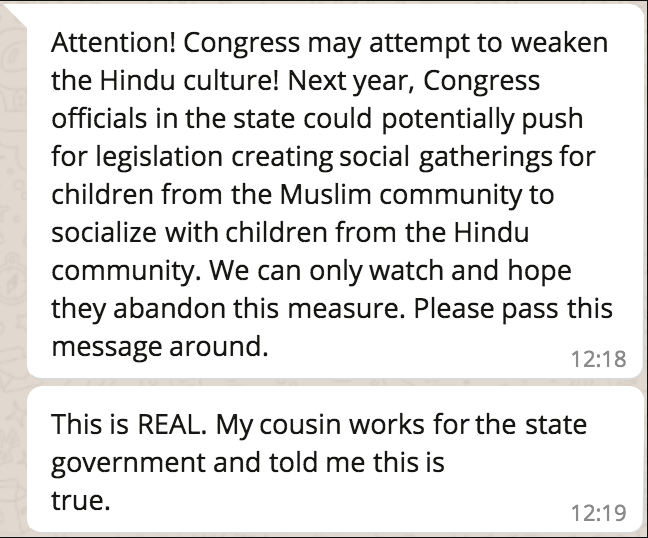} & \includegraphics[width=0.385\textwidth]{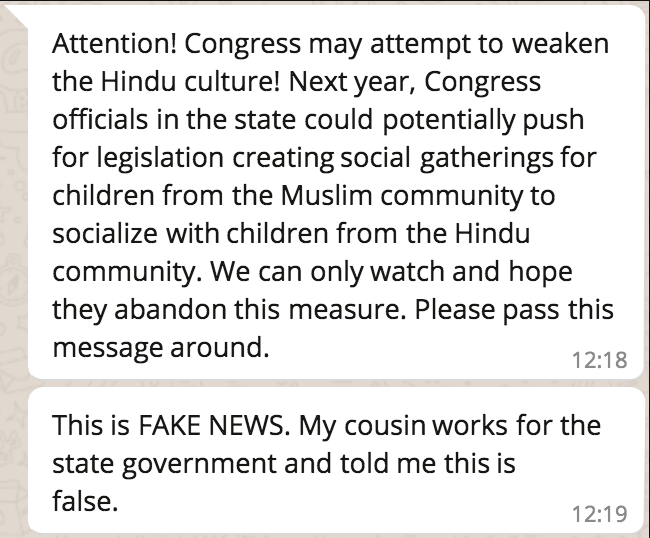} \\ \hline
Non-Partisan & \includegraphics[width=0.385\textwidth]{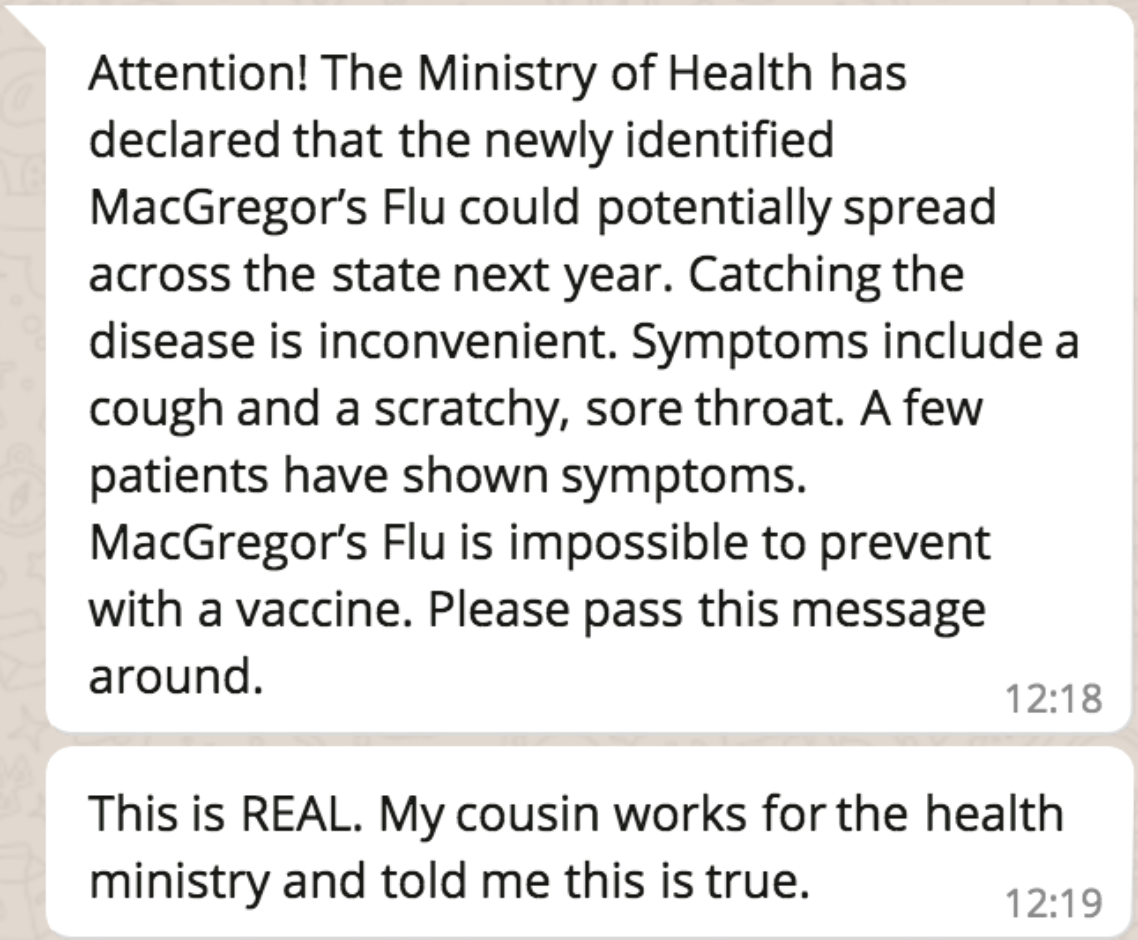} & \includegraphics[width=0.385\textwidth]{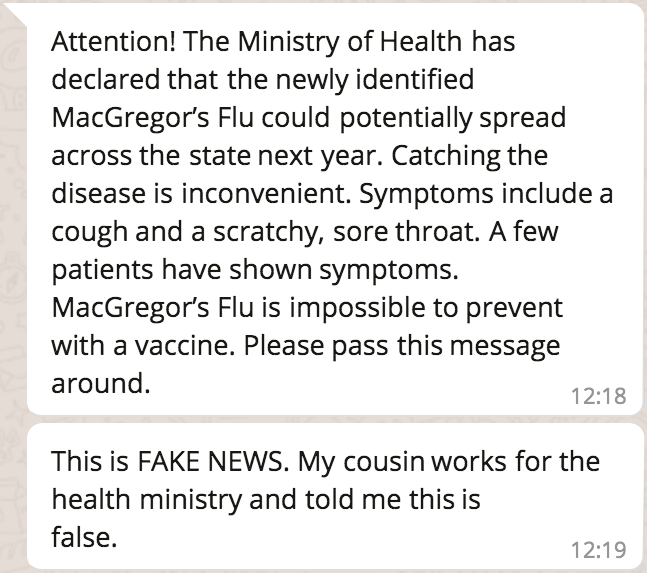} \\ \hline
\end{tabular}
\note{\textbf{Note:} India stimuli shown. Pakistan and Nigeria used parallel country-specific claims.}
\end{table}

\appsub{A4. Willingness to Self-Censor and Fear of Isolation Items}

Section 4.2 quotes one sample item from each disposition scale. Table A4 lists all thirteen items used to construct the willingness-to-self-censor and fear-of-isolation composites.

\begin{table}[ht]\centering\small
\textbf{Table A4. Willingness to Self-Censor and Fear of Isolation Items}\\[4pt]
\begin{tabular}{|l|p{0.82\textwidth}|}
\hline
WTSC01 & It is difficult for me to express my opinion if I think others won't agree with what I say. \\ \hline
WTSC02 & There have been many times when I have thought others around me were wrong but I didn't let them know. \\ \hline
WTSC03 & When I disagree with others, I'd rather go along with them than argue about it. \\ \hline
WTSC04 & It is easy for me to express my opinion around others who I think will disagree with me. \\ \hline
WTSC05 & I'd feel uncomfortable if someone asked my opinion and I knew that he or she wouldn't agree with me. \\ \hline
WTSC06 & I tend to speak my opinion only around friends or other people I trust. \\ \hline
WTSC07 & It is safer to keep quiet than publicly speak an opinion that you know most others don't share. \\ \hline
WTSC08 & If I disagree with others, I have no problem letting them know it. \\ \hline
FOI01 & It is scary to think about not being invited to social gatherings by people I know. \\ \hline
FOI02 & One of the worst things that could happen to me is to be excluded by people I know. \\ \hline
FOI03 & It would bother me if no one wanted to be around me. \\ \hline
FOI04 & I dislike feeling left out of social functions, parties, or other social gatherings. \\ \hline
FOI05 & It is important to me to fit into the group I am with. \\ \hline
\end{tabular}
\note{\textbf{Note:} WTSC04 and WTSC08 are reverse-worded and recoded (6 $-$ x). Each composite is the mean of within-country item z-scores, re-standardized within the country.}
\end{table}

\appsection{Appendix B. Robustness of Main Estimates}

This appendix provides robustness tests of the main results by varying our choice of model, the particular respondents or messages, or  the platform. Table B1 repeats the test of each hypothesis (H1a to H6) with a logit model. The pooled conclusions for H1a to H5 are the same as with OLS. Support for H6 is slightly weaker for sharing intention. Both pooled interactions for choosing the single individual remain significant. Table B2 addresses the concern that the positive associations of WTSC and FOI with sharing come from uncontroversial messages, from respondents who believed the message, or from a tendency to agree with any statement. It excludes each in turn, and the associations remain positive in every subsample and significant in India and Nigeria. Table B3 addresses the concern that the results for H1b to H4 and H6 reflect SNS audiences that were already in place. It uses only the MIM observations, where respondents chose the recipient after seeing the message. The pooled estimates are similar for sharing, predictability, control, and strong ties, and for the interaction between perceived inaccuracy and WTSC on sharing. Two results do not hold on MIM. The fraction of colleagues, acquaintances, and strangers does not decline with either disposition, and neither disposition significantly changes how perceived inaccuracy relates to the choice of the individual over the group.

For the last subsample in Table B2, the consistent responders, we used the WTSC items to detect potential acquiescence. Six of the eight WTSC items are keyed so that agreement indicates greater self-censorship and two are reverse-worded. In this subsample only, we drop respondents whose means on the two sets, before recoding, differ by less than 0.5 points. This removes 1,162 of the 2,740 respondents (42\%) and leaves 1,578 (512 in India, 489 in Pakistan, and 577 in Nigeria). FOI contains no reverse-worded items, thus we treat acquiescence as a stable response style identified by the WTSC items. The pooled associations of WTSC and FOI with sharing intention also remain positive and significant with a cutoff of 0.25 (806 respondents removed) or 0.75 (1,696 removed), although they are smaller at the stricter cutoff.

\begin{table}[t]
{\small\setlength{\tabcolsep}{4.5pt}\renewenvironment{table}[1][]{\centering}{\par}\begin{table}[H]\centering
\resizebox{\ifdim\width>\textwidth \textwidth\else \width\fi}{!}{%
\begin{tabular}{|l|c|c|c|c|}
\hline
\multicolumn{5}{|l|}{\cellcolor{black}\textcolor{white}{\textbf{Table B1. Logit Estimates for Each Hypothesis}}} \\
\hline
 & \textbf{India} & \textbf{Pakistan} & \textbf{Nigeria} & \textbf{Pooled} \\ \hline
 & (1) & (2) & (3) & (4) \\ \hline
\multicolumn{5}{|l|}{\textit{Panel A: Message attributes}} \\ \hline
\quad Partisan message: sharing (H1a) & $-0.404^{***}$ (0.111) & $-0.161$ (0.110) & Not tested & $-0.294^{***}$ (0.077) \\ \hline
\quad Implausible message: sharing (H1a) & $-0.157$ (0.110) & $0.044$ (0.109) & $-0.309^{**}$ (0.108) & $-0.146^{*}$ (0.062) \\ \hline
\quad Perceived inaccuracy: sharing (H1a) & $-0.522^{***}$ (0.048) & $-0.268^{***}$ (0.059) & $-0.611^{***}$ (0.054) & $-0.486^{***}$ (0.030) \\ \hline
\quad Partisan message: chose single individual (H1b) & $0.278^{*}$ (0.129) & $0.481^{***}$ (0.138) & Not tested & $0.374^{***}$ (0.094) \\ \hline
\quad Implausible message: chose single individual (H1b) & $0.215$ (0.129) & $-0.133$ (0.137) & $0.056$ (0.149) & $0.066$ (0.079) \\ \hline
\quad Perceived inaccuracy: chose single individual (H1b) & $0.119^{*}$ (0.048) & $-0.039$ (0.064) & $0.104$ (0.065) & $0.069^{*}$ (0.032) \\ \hline
\multicolumn{5}{|l|}{\textit{Panel B: Willingness to self-censor}} \\ \hline
\quad Sharing (H2b) & $0.353^{***}$ (0.066) & $0.092$ (0.074) & $0.189^{**}$ (0.058) & $0.237^{***}$ (0.037) \\ \hline
\quad Predictability (H3) & $0.224^{***}$ (0.058) & $0.077$ (0.067) & $0.078$ (0.058) & $0.168^{***}$ (0.034) \\ \hline
\quad Control (H3) & $0.392^{***}$ (0.061) & $0.265^{***}$ (0.072) & $0.218^{***}$ (0.063) & $0.326^{***}$ (0.037) \\ \hline
\quad Strong-tie share (H4) & $0.223^{***}$ (0.039) & $0.065$ (0.035) & $0.161^{***}$ (0.038) & $0.159^{***}$ (0.022) \\ \hline
\quad Colleagues, acquaintances, strangers (H4) & $-0.129^{**}$ (0.045) & $-0.097$ (0.057) & $-0.213^{***}$ (0.054) & $-0.130^{***}$ (0.029) \\ \hline
\quad Audience belief $\times$ WTSC: own accuracy rating (H5) & $0.704^{**}$ (0.221) & $0.244$ (0.265) & $0.111$ (0.294) & $0.482^{**}$ (0.149) \\ \hline
\quad Perceived inaccuracy $\times$ WTSC: sharing (H6) & $0.020$ (0.044) & $0.074$ (0.058) & $0.098^{*}$ (0.049) & $0.048$ (0.028) \\ \hline
\quad Perceived inaccuracy $\times$ WTSC: chose single individual (H6) & $-0.077$ (0.046) & $-0.070$ (0.057) & $-0.066$ (0.061) & $-0.071^{*}$ (0.030) \\ \hline
\multicolumn{5}{|l|}{\textit{Panel C: Fear of isolation}} \\ \hline
\quad Sharing (H2b) & $0.461^{***}$ (0.070) & $0.285^{***}$ (0.070) & $0.300^{***}$ (0.059) & $0.358^{***}$ (0.037) \\ \hline
\quad Predictability (H3) & $0.467^{***}$ (0.067) & $0.367^{***}$ (0.067) & $0.246^{***}$ (0.057) & $0.385^{***}$ (0.037) \\ \hline
\quad Control (H3) & $0.477^{***}$ (0.063) & $0.428^{***}$ (0.068) & $0.372^{***}$ (0.063) & $0.452^{***}$ (0.037) \\ \hline
\quad Strong-tie share (H4) & $0.228^{***}$ (0.042) & $0.211^{***}$ (0.038) & $0.154^{***}$ (0.040) & $0.210^{***}$ (0.023) \\ \hline
\quad Colleagues, acquaintances, strangers (H4) & $-0.011$ (0.049) & $-0.070$ (0.056) & $-0.039$ (0.055) & $-0.028$ (0.030) \\ \hline
\quad Audience belief $\times$ FOI: own accuracy rating (H5) & $0.900^{***}$ (0.230) & $0.787^{**}$ (0.266) & $0.575$ (0.299) & $0.844^{***}$ (0.152) \\ \hline
\quad Perceived inaccuracy $\times$ FOI: sharing (H6) & $-0.086$ (0.048) & $0.128^{*}$ (0.065) & $-0.008$ (0.051) & $-0.011$ (0.030) \\ \hline
\quad Perceived inaccuracy $\times$ FOI: chose single individual (H6) & $-0.081$ (0.044) & $-0.172^{**}$ (0.062) & $-0.057$ (0.063) & $-0.097^{**}$ (0.030) \\ \hline
Political discussion frequency & Yes & Yes & Yes & Yes \\ \hline
Country fixed effects & No & No & No & Yes \\ \hline
\end{tabular}}
\end{table}
}
\note{\footnotesize\textbf{Note:} Each cell comes from a separate model, with the hypothesis it tests in parentheses. Panels B and C report the disposition coefficient (log-odds per standard deviation), or the interaction term in the rows with $\times$. Chose single individual uses a binary logit, the strong-tie share a fractional logit, and all other outcomes an ordered logit. The colleagues, acquaintances, strangers row uses the fraction of those roles named. The H4 rows combine MIM and SNS, while Figure 5 shows them separately. Chose single individual is 1 if the respondent picked the named individual over the group and SNS, and 0 otherwise, as in Tables 1 and 8. The H5 rows regress the respondent's own accuracy rating on the share of the SNS audience expected to find the message accurate, the disposition, and their interaction, which differs from the sliding-window method in Table 6. Perceived inaccuracy is mean-centered in the interactions. Sharing, predictability, control, and H4 models include a platform indicator. Signs match the OLS estimates of the same models in 83 of the 86 cells, and none of the three that differ is significant.  Standard errors clustered at the respondent level in parentheses. Observations (India, Pakistan, Nigeria, pooled): 1,968, 1,769, 1,674, 5,411 for sharing, predictability, and control; 980, 863, 828, 2,671 for chose single individual and H5; 1,968, 1,769, 1,576, 5,313 for H4. The pooled partisan models use 3,737 for sharing and 1,843 for chose single individual. *p $<$ 0.05; **p $<$ 0.01; ***p $<$ 0.001.}
\end{table}

\begin{table}[t]
{\small\setlength{\tabcolsep}{4.5pt}\renewenvironment{table}[1][]{\centering}{\par}\begin{table}[H]\centering
\resizebox{\ifdim\width>\textwidth \textwidth\else \width\fi}{!}{%
\begin{tabular}{|l|c|c|c|c|}
\hline
\multicolumn{5}{|l|}{\cellcolor{black}\textcolor{white}{\textbf{Table B2. Disposition Effects on Sharing Intention in Robustness Subsamples}}} \\
\hline
 & \textbf{India} & \textbf{Pakistan} & \textbf{Nigeria} & \textbf{Pooled} \\ \hline
 & (1) & (2) & (3) & (4) \\ \hline
\multicolumn{5}{|l|}{\textit{Panel A: Willingness to self-censor}} \\ \hline
\quad Full sample & \makecell{$0.211^{***}$ \\ (0.041)} & \makecell{$0.055$ \\ (0.043)} & \makecell{$0.139^{**}$ \\ (0.042)} & \makecell{$0.155^{***}$ \\ (0.024)} \\ \hline
\quad Partisan or implausible message & \makecell{$0.245^{***}$ \\ (0.051)} & \makecell{$0.075$ \\ (0.049)} & \makecell{$0.145^{*}$ \\ (0.061)} & \makecell{$0.177^{***}$ \\ (0.030)} \\ \hline
\quad Rated message inaccurate or unsure & \makecell{$0.174^{**}$ \\ (0.055)} & \makecell{$0.086$ \\ (0.052)} & \makecell{$0.155^{**}$ \\ (0.048)} & \makecell{$0.142^{***}$ \\ (0.030)} \\ \hline
\quad Consistent responders on reverse-worded items & \makecell{$0.160^{**}$ \\ (0.049)} & \makecell{$0.011$ \\ (0.048)} & \makecell{$0.132^{**}$ \\ (0.046)} & \makecell{$0.108^{***}$ \\ (0.028)} \\ \hline
\multicolumn{5}{|l|}{\textit{Panel B: Fear of isolation}} \\ \hline
\quad Full sample & \makecell{$0.267^{***}$ \\ (0.042)} & \makecell{$0.171^{***}$ \\ (0.042)} & \makecell{$0.215^{***}$ \\ (0.042)} & \makecell{$0.233^{***}$ \\ (0.024)} \\ \hline
\quad Partisan or implausible message & \makecell{$0.298^{***}$ \\ (0.052)} & \makecell{$0.151^{**}$ \\ (0.047)} & \makecell{$0.241^{***}$ \\ (0.058)} & \makecell{$0.244^{***}$ \\ (0.030)} \\ \hline
\quad Rated message inaccurate or unsure & \makecell{$0.158^{**}$ \\ (0.058)} & \makecell{$0.225^{***}$ \\ (0.051)} & \makecell{$0.144^{**}$ \\ (0.048)} & \makecell{$0.180^{***}$ \\ (0.030)} \\ \hline
\quad Consistent responders on reverse-worded items & \makecell{$0.205^{***}$ \\ (0.058)} & \makecell{$0.155^{**}$ \\ (0.056)} & \makecell{$0.242^{***}$ \\ (0.048)} & \makecell{$0.210^{***}$ \\ (0.031)} \\ \hline
Platform and political discussion frequency & Yes & Yes & Yes & Yes \\ \hline
Country fixed effects & No & No & No & Yes \\ \hline
\multicolumn{5}{|l|}{\textit{Panel C: Observations in each subsample}} \\ \hline
\quad Full sample & 1,968 & 1,769 & 1,674 & 5,411 \\ \hline
\quad Partisan or implausible message & 1,470 & 1,327 & 805 & 3,602 \\ \hline
\quad Rated message inaccurate or unsure & 1,209 & 1,164 & 1,249 & 3,622 \\ \hline
\quad Consistent responders on reverse-worded items & 1,019 & 950 & 1,147 & 3,116 \\ \hline
\end{tabular}}
\end{table}
}
\note{\textbf{Note:} Consistent responders are respondents whose mean agreement with the six regular and two reverse-worded willingness-to-self-censor items differs by at least 0.5 points (Appendix B). Standard errors clustered at the respondent level in parentheses. *p $<$ 0.05; **p $<$ 0.01; ***p $<$ 0.001.}
\end{table}

In Table B3, each cell is one coefficient from a separate regression, using only the MIM observations. The rows are different analyses from the main text, not covariates in a single model, and each is labeled with the hypothesis it tests. H1a is not included because Table C1 already reports it for MIM, and H5 is not included because it is tested on the SNS audience.

\begin{table}[t]
{\small\setlength{\tabcolsep}{4.5pt}\renewenvironment{table}[1][]{\centering}{\par}\begin{table}[H]\centering
\resizebox{\ifdim\width>\textwidth \textwidth\else \width\fi}{!}{%
\begin{tabular}{|l|c|c|c|c|}
\hline
\multicolumn{5}{|l|}{\cellcolor{black}\textcolor{white}{\textbf{Table B3. Main Estimates Using Only the Messaging (MIM) Audience}}} \\
\hline
 & \textbf{India} & \textbf{Pakistan} & \textbf{Nigeria} & \textbf{Pooled} \\ \hline
 & (1) & (2) & (3) & (4) \\ \hline
\multicolumn{5}{|l|}{\textit{Panel A: Message attributes}} \\ \hline
\quad Partisan message: prefers individual (H1b) & $0.022$ (0.031) & $0.077^{*}$ (0.032) & Not tested & $0.048^{*}$ (0.022) \\ \hline
\quad Implausible message: prefers individual (H1b) & $0.039$ (0.031) & $-0.021$ (0.033) & $0.047$ (0.034) & $0.022$ (0.019) \\ \hline
\quad Perceived inaccuracy: prefers individual (H1b) & $0.020$ (0.011) & $0.019$ (0.015) & $0.038^{**}$ (0.014) & $0.025^{***}$ (0.007) \\ \hline
\multicolumn{5}{|l|}{\textit{Panel B: Willingness to self-censor}} \\ \hline
\quad Sharing (H2b) & $0.217^{***}$ (0.043) & $0.071$ (0.046) & $0.113^{*}$ (0.046) & $0.161^{***}$ (0.026) \\ \hline
\quad Predictability (H3) & $0.104^{**}$ (0.033) & $0.050$ (0.041) & $0.074$ (0.045) & $0.099^{***}$ (0.023) \\ \hline
\quad Control (H3) & $0.186^{***}$ (0.037) & $0.173^{***}$ (0.042) & $0.189^{***}$ (0.049) & $0.203^{***}$ (0.024) \\ \hline
\quad Strong-tie share (H4) & $0.030^{**}$ (0.011) & $0.034^{*}$ (0.014) & $0.045^{***}$ (0.013) & $0.038^{***}$ (0.007) \\ \hline
\quad Colleagues, acquaintances, strangers (H4) & $0.012$ (0.008) & $-0.014$ (0.008) & $-0.016$ (0.009) & $-0.004$ (0.005) \\ \hline
\quad Perceived inaccuracy $\times$ WTSC: sharing (H6) & $0.043$ (0.026) & $0.043$ (0.035) & $0.061$ (0.035) & $0.042^{*}$ (0.018) \\ \hline
\quad Perceived inaccuracy $\times$ WTSC: prefers individual (H6) & $-0.013$ (0.011) & $-0.007$ (0.014) & $-0.011$ (0.013) & $-0.011$ (0.007) \\ \hline
\multicolumn{5}{|l|}{\textit{Panel C: Fear of isolation}} \\ \hline
\quad Sharing (H2b) & $0.259^{***}$ (0.046) & $0.182^{***}$ (0.044) & $0.185^{***}$ (0.047) & $0.233^{***}$ (0.026) \\ \hline
\quad Predictability (H3) & $0.215^{***}$ (0.037) & $0.182^{***}$ (0.039) & $0.116^{*}$ (0.045) & $0.192^{***}$ (0.024) \\ \hline
\quad Control (H3) & $0.226^{***}$ (0.040) & $0.230^{***}$ (0.041) & $0.241^{***}$ (0.049) & $0.252^{***}$ (0.025) \\ \hline
\quad Strong-tie share (H4) & $0.031^{**}$ (0.012) & $0.067^{***}$ (0.014) & $0.035^{**}$ (0.013) & $0.047^{***}$ (0.008) \\ \hline
\quad Colleagues, acquaintances, strangers (H4) & $0.022^{**}$ (0.008) & $-0.009$ (0.007) & $0.011$ (0.009) & $0.009^{*}$ (0.005) \\ \hline
\quad Perceived inaccuracy $\times$ FOI: sharing (H6) & $-0.012$ (0.028) & $0.085^{*}$ (0.037) & $0.037$ (0.035) & $0.020$ (0.019) \\ \hline
\quad Perceived inaccuracy $\times$ FOI: prefers individual (H6) & $-0.010$ (0.010) & $-0.004$ (0.014) & $-0.007$ (0.014) & $-0.008$ (0.007) \\ \hline
Political discussion frequency & Yes & Yes & Yes & Yes \\ \hline
Country fixed effects & No & No & No & Yes \\ \hline
\end{tabular}}
\end{table}
}
\note{\textbf{Note:} Estimates repeat the main tests with OLS on the MIM observations. Panel A reports the coefficient on the message attribute. Panels B and C report the coefficient on the disposition named in the panel heading, or the interaction term in the rows with $\times$. The colleagues, acquaintances, strangers row uses the fraction of those roles named. Prefers individual is the MIM-only version of H1b, because SNS is not an option here. It is 1 if the respondent preferred the named individual over the named group as the recipient, and 0 otherwise. Perceived inaccuracy is mean-centered in the interactions. The H4 rows repeat the MIM columns of Table D1, which also reports family, partner, and friends, but the stars here use unadjusted p-values. Standard errors in parentheses are clustered at the respondent level. n = 988 (India), 906 (Pakistan), 846 (Nigeria), 2,740 (pooled); the pooled partisan models use 1,894 (India and Pakistan). *p $<$ 0.05; **p $<$ 0.01; ***p $<$ 0.001.}
\end{table}

\appsection{Appendix C. Message Manipulations}

This appendix reports the effects of the message attributes in full and tests whether they depend on WTSC and FOI. Table C1 shows that the effects in Section 5.1 (H1a) are not specific to one country or platform. It regresses sharing intention on each attribute separately for each country and platform, controlling for political discussion frequency. Table C2 tests whether these effects are weaker among respondents higher in WTSC and FOI (H6). It interacts each attribute with each disposition, where a positive interaction means a weaker effect. As in the main text, we lack sufficient power for these interaction effects in each country and only the pooled interaction between perceived inaccuracy and WTSC is significant. Table C3 repeats this test for the choice of the single individual, using the two randomized attributes, and none of the interactions is significant.

\begin{table}[ht]
{\small\setlength{\tabcolsep}{4.5pt}\renewenvironment{table}[1][]{\centering}{\par}\begin{table}[H]\centering
\resizebox{\ifdim\width>\textwidth \textwidth\else \width\fi}{!}{%
\begin{tabular}{|l|c|c|c|c|c|c|c|c|}
\hline
\multicolumn{9}{|l|}{\cellcolor{black}\textcolor{white}{\textbf{Table C1. Effects of the Message Attributes on Sharing Intention, by Platform}}} \\
\hline
 & \multicolumn{2}{c|}{\textbf{India}} & \multicolumn{2}{c|}{\textbf{Pakistan}} & \multicolumn{2}{c|}{\textbf{Nigeria}} & \multicolumn{2}{c|}{\textbf{Pooled}} \\ \hline
 & \textbf{MIM} & \textbf{SNS} & \textbf{MIM} & \textbf{SNS} & \textbf{MIM} & \textbf{SNS} & \textbf{MIM} & \textbf{SNS} \\ \hline
 & (1) & (2) & (3) & (4) & (5) & (6) & (7) & (8) \\ \hline
Implausible message & \makecell{$-0.183^{*}$ \\ (0.077)} & \makecell{$-0.094$ \\ (0.075)} & \makecell{$0.013$ \\ (0.080)} & \makecell{$0.056$ \\ (0.081)} & \makecell{$-0.178^{*}$ \\ (0.091)} & \makecell{$-0.252^{**}$ \\ (0.096)} & \makecell{$-0.125^{**}$ \\ (0.048)} & \makecell{$-0.098^{*}$ \\ (0.049)} \\ \hline
Partisan message & \makecell{$-0.231^{**}$ \\ (0.077)} & \makecell{$-0.282^{***}$ \\ (0.074)} & \makecell{$-0.090$ \\ (0.080)} & \makecell{$-0.120$ \\ (0.081)} & Not tested & Not tested & \makecell{$-0.170^{**}$ \\ (0.056)} & \makecell{$-0.215^{***}$ \\ (0.056)} \\ \hline
Perceived inaccuracy & \makecell{$-0.303^{***}$ \\ (0.029)} & \makecell{$-0.290^{***}$ \\ (0.028)} & \makecell{$-0.210^{***}$ \\ (0.038)} & \makecell{$-0.146^{***}$ \\ (0.041)} & \makecell{$-0.424^{***}$ \\ (0.038)} & \makecell{$-0.379^{***}$ \\ (0.040)} & \makecell{$-0.331^{***}$ \\ (0.019)} & \makecell{$-0.285^{***}$ \\ (0.020)} \\ \hline
Political discussion frequency & Yes & Yes & Yes & Yes & Yes & Yes & Yes & Yes \\ \hline
Country fixed effects & No & No & No & No & No & No & Yes & Yes \\ \hline
\end{tabular}}
\end{table}
}
\note{\textbf{Note:} Each cell comes from a separate regression of sharing intention on the row variable, controlling for political discussion frequency on the platform, with robust standard errors in parentheses. Perceived inaccuracy is 6 minus the 1--5 accuracy rating. Pooled models add country fixed effects. Figure 2 plots the estimates for the two randomized attributes. Respondents (India, Pakistan, Nigeria, pooled): MIM, n = 988, 906, 846, 2,740; SNS, n = 980, 863, 828, 2,671. The partisan message models exclude Nigeria (pooled n = 1,894 for MIM and 1,843 for SNS). *p $<$ 0.05; **p $<$ 0.01; ***p $<$ 0.001.}
\end{table}

\begin{table}[t]
{\small\setlength{\tabcolsep}{4.5pt}\renewenvironment{table}[1][]{\centering}{\par}\begin{table}[H]\centering
\resizebox{\ifdim\width>\textwidth \textwidth\else \width\fi}{!}{%
\begin{tabular}{|l|c|c|c|c|}
\hline
\multicolumn{5}{|l|}{\cellcolor{black}\textcolor{white}{\textbf{Table C2. Interactions Between Message Attributes and Dispositions}}} \\
\hline
 & \textbf{India} & \textbf{Pakistan} & \textbf{Nigeria} & \textbf{Pooled} \\ \hline
 & (1) & (2) & (3) & (4) \\ \hline
\multicolumn{5}{|l|}{\textit{Panel A: Interactions with willingness to self-censor}} \\ \hline
\quad Partisan message $\times$ willingness to self-censor & \makecell{$0.089$ \\ (0.075)} & \makecell{$0.034$ \\ (0.086)} & Not tested & \makecell{$0.063$ \\ (0.058)} \\ \hline
\quad Implausible message $\times$ willingness to self-censor & \makecell{$0.005$ \\ (0.076)} & \makecell{$0.136$ \\ (0.085)} & \makecell{$0.017$ \\ (0.084)} & \makecell{$0.049$ \\ (0.048)} \\ \hline
\quad Perceived inaccuracy $\times$ willingness to self-censor & \makecell{$0.045$ \\ (0.023)} & \makecell{$0.038$ \\ (0.033)} & \makecell{$0.058$ \\ (0.032)} & \makecell{$0.042^{*}$ \\ (0.017)} \\ \hline
\multicolumn{5}{|l|}{\textit{Panel B: Interactions with fear of isolation}} \\ \hline
\quad Partisan message $\times$ fear of isolation & \makecell{$0.103$ \\ (0.071)} & \makecell{$-0.024$ \\ (0.082)} & Not tested & \makecell{$0.043$ \\ (0.055)} \\ \hline
\quad Implausible message $\times$ fear of isolation & \makecell{$-0.005$ \\ (0.073)} & \makecell{$0.027$ \\ (0.081)} & \makecell{$0.061$ \\ (0.084)} & \makecell{$0.031$ \\ (0.046)} \\ \hline
\quad Perceived inaccuracy $\times$ fear of isolation & \makecell{$-0.005$ \\ (0.026)} & \makecell{$0.064$ \\ (0.037)} & \makecell{$0.011$ \\ (0.031)} & \makecell{$0.013$ \\ (0.018)} \\ \hline
Main effects of message attribute and disposition & Yes & Yes & Yes & Yes \\ \hline
Platform and political discussion frequency & Yes & Yes & Yes & Yes \\ \hline
Country fixed effects & No & No & No & Yes \\ \hline
\end{tabular}}
\end{table}
}
\note{\textbf{Note:} Each cell is the interaction term from a regression of sharing intention on the message attribute, the disposition and their product. The audience-curation account predicts positive interactions for all three message attributes. Nineteen of the 22 estimates carry the predicted sign; only the pooled perceived inaccuracy $\times$ willingness to self-censor interaction is significant at p $<$ 0.05. Standard errors clustered at the respondent level in parentheses. Observations: 1,968 (India), 1,769 (Pakistan), 1,674 (Nigeria), and 5,411 (pooled); the pooled partisan models use 3,737 (India and Pakistan). *p $<$ 0.05; **p $<$ 0.01; ***p $<$ 0.001.}
\end{table}

\begin{table}[t]
{\small\setlength{\tabcolsep}{4.5pt}\renewenvironment{table}[1][]{\centering}{\par}\begin{table}[H]\centering
\resizebox{\ifdim\width>\textwidth \textwidth\else \width\fi}{!}{%
\begin{tabular}{|l|c|c|c|c|}
\hline
\multicolumn{5}{|l|}{\cellcolor{black}\textcolor{white}{\textbf{Table C3. Interactions Between Randomized Message Attributes and Dispositions}}} \\
\multicolumn{5}{|l|}{\cellcolor{black}\textcolor{white}{\textbf{in Choosing the Single Individual}}} \\
\hline
 & \textbf{India} & \textbf{Pakistan} & \textbf{Nigeria} & \textbf{Pooled} \\ \hline
 & (1) & (2) & (3) & (4) \\ \hline
\multicolumn{5}{|l|}{\textit{Panel A: Interactions with willingness to self-censor}} \\ \hline
\quad Partisan message $\times$ willingness to self-censor & \makecell{$-0.013$ \\ (0.032)} & \makecell{$-0.022$ \\ (0.033)} & Not tested & \makecell{$-0.018$ \\ (0.023)} \\ \hline
\quad Implausible message $\times$ willingness to self-censor & \makecell{$-0.005$ \\ (0.032)} & \makecell{$0.060$ \\ (0.033)} & \makecell{$0.009$ \\ (0.032)} & \makecell{$0.023$ \\ (0.019)} \\ \hline
\multicolumn{5}{|l|}{\textit{Panel B: Interactions with fear of isolation}} \\ \hline
\quad Partisan message $\times$ fear of isolation & \makecell{$-0.026$ \\ (0.032)} & \makecell{$0.002$ \\ (0.034)} & Not tested & \makecell{$-0.014$ \\ (0.023)} \\ \hline
\quad Implausible message $\times$ fear of isolation & \makecell{$0.035$ \\ (0.032)} & \makecell{$0.000$ \\ (0.034)} & \makecell{$-0.037$ \\ (0.033)} & \makecell{$0.003$ \\ (0.019)} \\ \hline
\end{tabular}}
\end{table}
}
\note{\textbf{Note:} Each cell is the interaction term from a separate OLS regression of a 0/1 indicator for choosing the single individual, rather than the group or SNS, on the message attribute, the disposition, and their product, with one row per respondent and robust standard errors in parentheses. All models control for political discussion frequency on both platforms, and pooled models add country fixed effects. Respondents: n = 980 (India), 863 (Pakistan), 828 (Nigeria), 2,671 (pooled); the partisan message models exclude Nigeria (pooled n = 1,843). *p $<$ 0.05; **p $<$ 0.01; ***p $<$ 0.001.}
\end{table}

\appsection{Appendix D. Audience Composition}

This appendix supports the H4 results in Section 5.4. Table D1 reports the estimates in Figure 5, pooled and by country. Figure D1 shows the full audience composition and reports the coefficient on WTSC and FOI with each relationship role as the outcome. The p-values are adjusted for multiple testing using Benjamini-Hochberg correction. Both dispositions are positively associated with the strong-tie share in all three countries, except for WTSC on SNS in Pakistan. In Pakistan, neither disposition is significantly associated with the fraction of family, partner, and friends or the fraction of colleagues, acquaintances, and strangers, so the pooled results for these roles reflect India and Nigeria. Table D2 shows how the results for colleagues, acquaintances, and strangers change when neighbors, schoolmates, and peer-group members are added.

\begin{table}[ht]
{\small\setlength{\tabcolsep}{4.5pt}\renewenvironment{table}[1][]{\centering}{\par}\begin{table}[H]\centering
\resizebox{\ifdim\width>\textwidth \textwidth\else \width\fi}{!}{%
\begin{tabular}{|l|c|c|c|c|}
\hline
\multicolumn{5}{|l|}{\cellcolor{black}\textcolor{white}{\textbf{Table D1. Audience composition by disposition: pooled and by country}}} \\ \hline
 & \multicolumn{2}{c|}{\textbf{MIM audience}} & \multicolumn{2}{c|}{\textbf{SNS audience}} \\ \hline
 & \textbf{WTSC} & \textbf{FOI} & \textbf{WTSC} & \textbf{FOI} \\ \hline
 & (1) & (2) & (3) & (4) \\ \hline
\multicolumn{5}{|l|}{\textit{Panel A: Pooled (n = 2,740 MIM, 2,573 SNS)}} \\ \hline
\quad Strong-tie share & \makecell{$0.038^{***}$ (0.007) \\ {[$<$0.001]}} & \makecell{$0.047^{***}$ (0.008) \\ {[$<$0.001]}} & \makecell{$0.032^{***}$ (0.006) \\ {[$<$0.001]}} & \makecell{$0.046^{***}$ (0.006) \\ {[$<$0.001]}} \\ \hline
\quad Family, partner, friends & \makecell{$0.022^{***}$ (0.004) \\ {[$<$0.001]}} & \makecell{$0.021^{***}$ (0.005) \\ {[$<$0.001]}} & \makecell{$-0.004$ (0.006) \\ {[0.493]}} & \makecell{$0.003$ (0.006) \\ {[0.609]}} \\ \hline
\quad Colleagues, acquaintances, strangers & \makecell{$-0.004$ (0.005) \\ {[0.493]}} & \makecell{$0.009^{*}$ (0.005) \\ {[0.053]}} & \makecell{$-0.042^{***}$ (0.007) \\ {[$<$0.001]}} & \makecell{$-0.021^{***}$ (0.007) \\ {[0.004]}} \\ \hline
\multicolumn{5}{|l|}{\textit{Panel B: India (n = 988 MIM, 980 SNS)}} \\ \hline
\quad Strong-tie share & \makecell{$0.030^{***}$ (0.011) \\ {[0.009]}} & \makecell{$0.031^{***}$ (0.012) \\ {[0.010]}} & \makecell{$0.055^{***}$ (0.009) \\ {[$<$0.001]}} & \makecell{$0.054^{***}$ (0.010) \\ {[$<$0.001]}} \\ \hline
\quad Family, partner, friends & \makecell{$0.040^{***}$ (0.007) \\ {[$<$0.001]}} & \makecell{$0.042^{***}$ (0.008) \\ {[$<$0.001]}} & \makecell{$-0.019^{**}$ (0.008) \\ {[0.014]}} & \makecell{$-0.002$ (0.008) \\ {[0.838]}} \\ \hline
\quad Colleagues, acquaintances, strangers & \makecell{$0.012$ (0.008) \\ {[0.138]}} & \makecell{$0.022^{***}$ (0.008) \\ {[0.009]}} & \makecell{$-0.057^{***}$ (0.009) \\ {[$<$0.001]}} & \makecell{$-0.031^{***}$ (0.011) \\ {[0.006]}} \\ \hline
\multicolumn{5}{|l|}{\textit{Panel C: Pakistan (n = 906 MIM, 863 SNS)}} \\ \hline
\quad Strong-tie share & \makecell{$0.034^{*}$ (0.014) \\ {[0.075]}} & \makecell{$0.067^{***}$ (0.014) \\ {[$<$0.001]}} & \makecell{$-0.002$ (0.010) \\ {[0.838]}} & \makecell{$0.034^{***}$ (0.010) \\ {[0.005]}} \\ \hline
\quad Family, partner, friends & \makecell{$-0.002$ (0.007) \\ {[0.838]}} & \makecell{$-0.002$ (0.007) \\ {[0.838]}} & \makecell{$0.007$ (0.010) \\ {[0.699]}} & \makecell{$0.008$ (0.009) \\ {[0.699]}} \\ \hline
\quad Colleagues, acquaintances, strangers & \makecell{$-0.014$ (0.008) \\ {[0.224]}} & \makecell{$-0.009$ (0.007) \\ {[0.455]}} & \makecell{$-0.015$ (0.012) \\ {[0.455]}} & \makecell{$-0.005$ (0.011) \\ {[0.835]}} \\ \hline
\multicolumn{5}{|l|}{\textit{Panel D: Nigeria (n = 846 MIM, 730 SNS)}} \\ \hline
\quad Strong-tie share & \makecell{$0.045^{***}$ (0.013) \\ {[0.002]}} & \makecell{$0.035^{**}$ (0.013) \\ {[0.018]}} & \makecell{$0.028^{**}$ (0.010) \\ {[0.010]}} & \makecell{$0.038^{***}$ (0.010) \\ {[$<$0.001]}} \\ \hline
\quad Family, partner, friends & \makecell{$0.021^{**}$ (0.008) \\ {[0.017]}} & \makecell{$0.021^{**}$ (0.009) \\ {[0.023]}} & \makecell{$-0.006$ (0.012) \\ {[0.657]}} & \makecell{$-0.002$ (0.012) \\ {[0.833]}} \\ \hline
\quad Colleagues, acquaintances, strangers & \makecell{$-0.016$ (0.009) \\ {[0.108]}} & \makecell{$0.011$ (0.009) \\ {[0.233]}} & \makecell{$-0.060^{***}$ (0.013) \\ {[$<$0.001]}} & \makecell{$-0.027^{*}$ (0.014) \\ {[0.078]}} \\ \hline
\end{tabular}}
\end{table}
\note{\textbf{Note:} Each cell is a separate OLS regression of the row outcome on the standardized disposition, controlling for political discussion frequency on the platform (and country fixed effects when pooled). Standard errors clustered by respondent in parentheses. Benjamini--Hochberg adjusted p-values in brackets, over the 12 tests in each panel. The rows listing relationship roles use the fraction of those roles named. $^{*}$, $^{**}$, $^{***}$: significant at a false discovery rate of 0.10, 0.05, 0.01.}
}
\end{table}

\begin{figure}[ht]
\centering
\includegraphics[width=\textwidth]{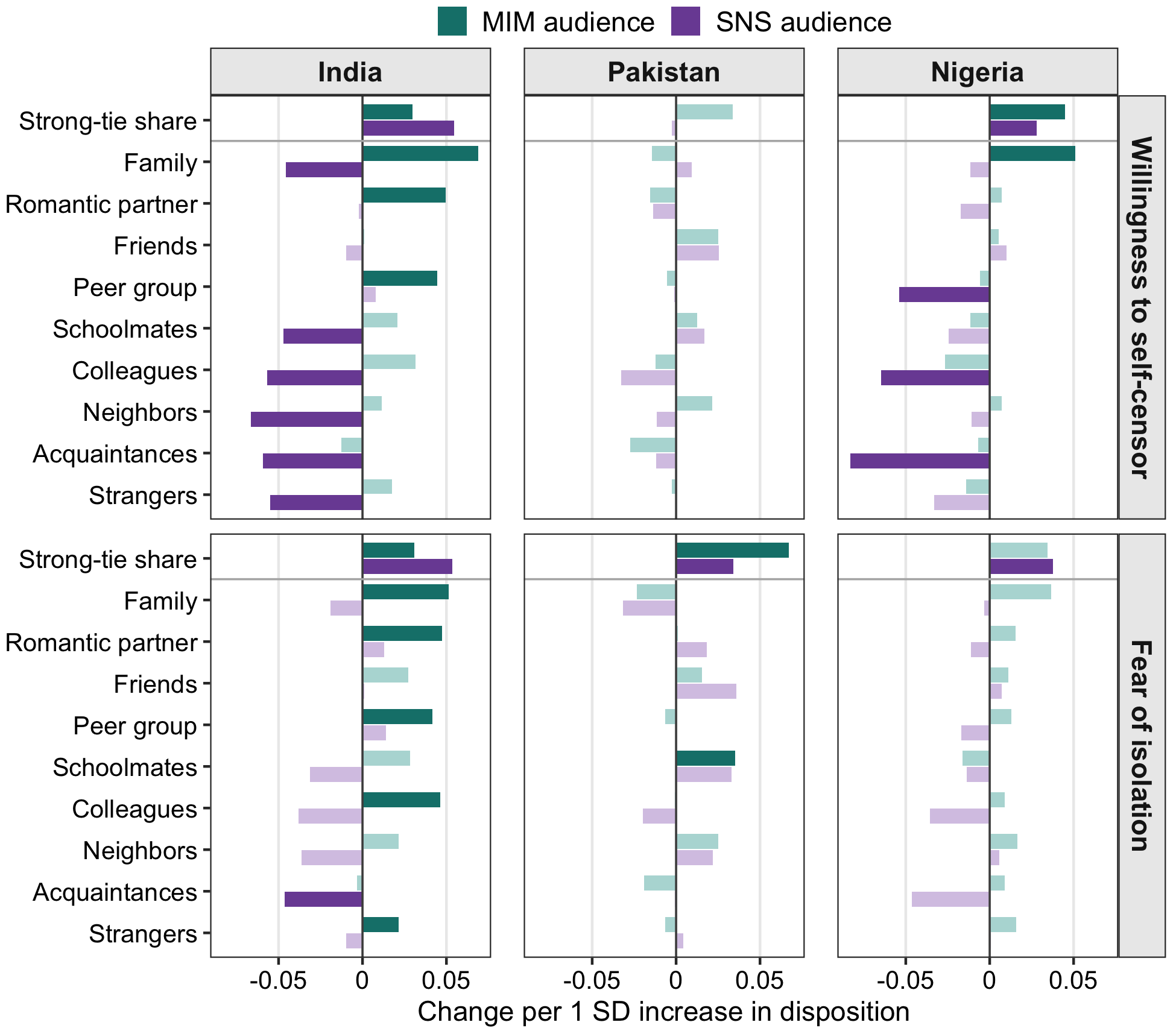}
\figcap{\textbf{Figure D1.} All ten audience outcomes by willingness to self-censor and fear of isolation, by country and platform. Each bar is the coefficient from a separate OLS regression of the row outcome on the standardized disposition, controlling for political discussion frequency on the platform, with standard errors clustered by respondent. The strong-tie share is the proportion of the audience who are close personal relationships; the other outcomes are 0/1 indicators that the audience includes that type of person. Dark bars are significant at a false discovery rate of 0.05 (Benjamini--Hochberg over the ten outcomes for each disposition, country, and platform); faded bars are not. Respondents: MIM n = 988 (India), 906 (Pakistan), 846 (Nigeria); SNS n = 980, 863, and 730.}
\end{figure}

\begin{table}[t]
{\small\setlength{\tabcolsep}{4.5pt}\renewenvironment{table}[1][]{\centering}{\par}\begin{table}[H]\centering
\resizebox{\ifdim\width>\textwidth \textwidth\else \width\fi}{!}{%
\begin{tabular}{|l|c|c|c|c|}
\hline
\multicolumn{5}{|l|}{\cellcolor{black}\textcolor{white}{\textbf{Table D2. Colleagues, acquaintances, strangers: adding other roles}}} \\ \hline
 & \multicolumn{2}{c|}{\textbf{MIM audience}} & \multicolumn{2}{c|}{\textbf{SNS audience}} \\ \hline
 & \textbf{WTSC} & \textbf{FOI} & \textbf{WTSC} & \textbf{FOI} \\ \hline
 & (1) & (2) & (3) & (4) \\ \hline
\multicolumn{5}{|l|}{\textit{Fraction of the listed roles named}} \\ \hline
\quad Colleagues, acquaintances, strangers & \makecell{$-0.004$ (0.005) \\ {[0.493]}} & \makecell{$0.009^{*}$ (0.005) \\ {[0.053]}} & \makecell{$-0.042^{***}$ (0.007) \\ {[$<$0.001]}} & \makecell{$-0.021^{***}$ (0.007) \\ {[0.004]}} \\ \hline
\quad Adding neighbors & \makecell{$0.001$ (0.004) \\ {[0.786]}} & \makecell{$0.013^{***}$ (0.004) \\ {[0.005]}} & \makecell{$-0.039^{***}$ (0.006) \\ {[$<$0.001]}} & \makecell{$-0.016^{**}$ (0.007) \\ {[0.021]}} \\ \hline
\quad Adding neighbors, schoolmates, peer group & \makecell{$0.005$ (0.004) \\ {[0.236]}} & \makecell{$0.015^{***}$ (0.004) \\ {[$<$0.001]}} & \makecell{$-0.031^{***}$ (0.006) \\ {[$<$0.001]}} & \makecell{$-0.011$ (0.006) \\ {[0.112]}} \\ \hline
\end{tabular}}
\end{table}
\note{\textbf{Note:} Each cell is a separate OLS regression of the row outcome on the standardized disposition, controlling for political discussion frequency on the platform and country fixed effects in the pooled sample. Standard errors clustered by respondent in parentheses. Each wider set replaces colleagues, acquaintances, and strangers in the 12 main tests before the Benjamini--Hochberg adjustment. Adjusted p-values are in brackets. Respondents: n = 2,740 (MIM) and 2,573 (SNS). $^{*}$, $^{**}$, $^{***}$: significant at a false discovery rate of 0.10, 0.05, 0.01.}
}
\end{table}

\end{document}